\documentclass[pdflatex,sn-mathphys-num]{sn-jnl}

\usepackage{graphicx}
\usepackage{multirow}
\usepackage{amsmath,amssymb,amsfonts}
\usepackage{amsthm}
\usepackage{mathrsfs}
\usepackage[title]{appendix}
\usepackage{xcolor}
\usepackage{textcomp}
\usepackage{manyfoot}
\usepackage{booktabs}
\usepackage{algorithm}
\usepackage{algorithmicx}
\usepackage{algpseudocode}
\usepackage{listings}
\usepackage{natbib}
\usepackage{placeins}
\usepackage[caption=false,font=footnotesize]{subfig}
\usepackage{hyperref}

\hypersetup{
    colorlinks=true,
    linkcolor=black,
    filecolor=black,
    urlcolor=blue,
    pdftitle={Matrix-free input-output analysis},
    pdfpagemode=FullScreen,
    }

\theoremstyle{thmstyleone}

\theoremstyle{thmstyletwo}

\theoremstyle{thmstylethree}

\begin{document}

\title{Matrix-free input-output analysis of wavy-wall channel flow with a physics-informed preconditioner}

\author[1]{\fnm{Jino} \sur{George}}\email{jino.george@uconn.edu}

\author[2]{\fnm{Baole} \sur{Wen}}\email{bwen@nyit.edu}

\author*[1]{\fnm{Chang} \sur{Liu}}\email{chang\_liu@uconn.edu}

\affil*[1]{\orgdiv{School of Mechanical, Aerospace, and Manufacturing Engineering}, \orgname{University of Connecticut}, \orgaddress{\city{Storrs}, \postcode{06269}, \state{CT}, \country{USA}}}

\affil[2]{\orgdiv{Department of Mathematics}, \orgname{New York Institute of Technology}, \orgaddress{\city{Old Westbury}, \postcode{11568}, \state{NY}, \country{USA}}}

\abstract{Input-output analysis has been widely employed to uncover flow sensitivity and inform flow control, while existing approaches are limited in their state-space dimension or rely on an efficient time stepper for large-scale problems. This work presents a matrix-free frequency-domain framework for input-output analysis of wavy-wall channel flow with two-dimensional base flows. This method only needs the action of the forward and adjoint frequency response operators without explicitly forming large-scale matrices. The associated large-scale systems of linear equations are iteratively solved using the generalized minimal residual method with a novel physics-informed preconditioner based on the resolvent operator associated with the streamwise-averaged base flow. We compare the accuracy and computational efficiency of the proposed matrix-free method with those of the previously developed sparse-matrix method for wavy-wall channel flow. The leading singular value and singular vectors show close agreement, while the matrix-free method is $19$ times faster than the sparse-matrix method and consumes only $1.8 \%$ of the memory demanded by the sparse-matrix method at the same spatial resolution of $170\times 170$. The matrix-free method further allows input-output analysis up to the grid size of $600\times 600$, corresponding to the state-space dimension of $\mathcal{O}(10^6)$, an order of magnitude larger than what is allowed by the sparse-matrix method with the same computational resources. We then conduct input-output analysis of flow between streamwise wavy walls at a higher Reynolds number enabled by this matrix-free method, and the resulting forcing mode shows a thinner peak compared with that at a lower Reynolds number.
}


\maketitle
\vspace{-1ex}
\section{Introduction}
\vspace{-1ex}

Input-output analysis of fluid flows examines frequency responses, impulse responses, and responses to stochastic forcing, with the aim of uncovering flow sensitivity, predicting coherent structures, and informing flow control \cite{farrell1993stochastic,jovanovic2001spatio,jovanovic2005componentwise,bagheri2009input,mckeon2010critical,zare2020stochastic,jovanovic2021bypass,frank2025choosing,liu2020input,liu2021structured,liu2022structured,liu2023structured,rolandi2024invitation}. Unlike linear stability analysis \cite{schmid2012stability,drazin2004hydrodynamic}, input-output analysis captures non-modal effects and is closely related to transient growth analysis \cite{farrell1988optimal,reddy1993energy}. Input-output (or resolvent) analysis has been utilized to characterize flow amplification in complex configurations, such as flows over airfoils \cite{yeh2019resolvent,yeh2020resolvent,rolandi2025biglobal,taira2026three} and cavities \cite{sun2020resolvent,liu2021acoustic}. 

However, input-output analysis of large-scale fluid systems associated with two-dimensional (2D) and three-dimensional (3D) base flows remains challenging, as it requires forming a large-scale state-space model, inverting the linearized operator to obtain the frequency response operator (or transfer function), and performing a singular value decomposition (SVD) to evaluate the $\mathcal{H}_\infty$ norm and identify the forcing and response modes. In particular, the computational cost of inversion and SVD scales cubically with the state-space dimension \cite{farghadan2025scalable}, and storing an explicit state-space model of a large-scale fluid system typically requires substantial memory. For example, input-output analysis based on explicitly formed dense matrices has been applied to flow over riblets for drag reduction \cite{chavarin2020resolvent,ran2021model}, but the associated memory and computational costs limit the number of Fourier modes that can be included in the analysis. 

To reduce memory requirements, sparse-matrix formulations exploit the sparsity of the discretized linearized operator, storing only its nonzero entries. These formulations then evaluate the action of the frequency response operator through a sparse direct solver (e.g., LU factorization) within an iterative SVD, so that the frequency response operator, which involves the inverse of the linearized operator, is never formed explicitly \cite{hou2024fast,rolandi2024invitation,george2026biglobal}. This enables input-output analysis at higher spatial resolution than full-matrix methods. Nevertheless, the fill-in of the LU factors, and hence the memory requirement, still grows rapidly with the number of grid points, and this growth can be particularly severe for spectral discretizations, whose 1D differentiation matrices are dense. Sparse-matrix formulations therefore still encounter a memory bottleneck at the high spatial resolution required for high-Reynolds-number flows or 3D base flows.

Matrix-free methods can effectively address the memory bottleneck for flows with 2D or 3D base flows, as they do not require constructing the discretized linearized operator (Jacobian) but only evaluating its \emph{action} on a given vector. Such matrix-free methods have been widely used in global linear stability analysis of 2D and 3D laminar base flows, where the leading eigenvalues are computed without explicitly forming the matrix of the eigenvalue problem, enabling the identification of instabilities in complex fluid flows \cite{theofilis2011global,bagheri2009matrix}. For example, Arnoldi methods combined with time steppers have been employed for global linear stability analysis of the jet in crossflow \cite{bagheri2009global} and of flow over a finite-span open cavity \cite{liu2016linear}, while Arnoldi methods supplied directly with the action of the linearized operator have been used for biglobal stability analysis of compressible open-cavity flows \cite{sun2017biglobal}.

Unlike global linear stability analysis, which requires only the forward linearized dynamics \cite{bagheri2009global,theofilis2011global}, singular-value-based input-output analysis requires the action of both the forward and adjoint frequency response operators. These actions are commonly obtained by integrating the forward and adjoint linearized equations in time under time-periodic forcing until the transient response decays and the system reaches a periodic state at the target frequency \cite{monokrousos2010global,martini2021efficient,farghadan2025scalable}. Alternatively, the response to exponentially decaying or multi-frequency forcing can be used to perform input-output analysis over all frequencies of interest simultaneously \cite{martini2021efficient,farghadan2025scalable}. However, these time-stepping-based matrix-free approaches typically require integration over sufficiently long times for the transient to decay \cite{monokrousos2010global}, particularly at low frequencies \cite{farghadan2025scalable}. Moreover, they rely on the numerical stability and computational efficiency of the underlying time stepper, and they introduce errors associated with temporal discretization and with the conversion between the time and frequency domains.

The action of the frequency response (or resolvent) operator can instead be evaluated directly in the frequency domain rather than approximated through time stepping, but this approach introduces the additional challenge of solving a large-scale system of linear equations. Because such systems are typically ill-conditioned and non-normal, iterative solvers may converge slowly at prohibitive computational cost, making effective preconditioning essential. \citet{brynjell2017computing} employed the generalized minimal residual method (GMRES) with a Laplacian-based preconditioner to compute the optimal forcing in a matrix-free framework. By avoiding long-time integration, their method eliminates the errors associated with transient decay and temporal discretization, and for a lid-driven cavity it requires up to 500 times fewer operator evaluations than exponential time stepping. Recent work has also accelerated Krylov-based iterative linear solvers using approximated proper orthogonal decomposition subspaces \citep{levrero2027nspod}, and recent matrix-free resolvent analysis of aerodynamic flows builds the preconditioner from a first-order Jacobian, which has about one-fifth as many nonzero entries as the Jacobian of the second-order finite-volume discretization \citep{kanchi2026matrix}. Nevertheless, these existing frameworks are not tailored to wall-bounded shear flows such as wavy-wall channel flow, where the spatial periodicity can be leveraged to design compact, physics-informed preconditioners that act on each streamwise Fourier mode and accelerate GMRES convergence within a matrix-free input-output analysis framework.

This work proposes a matrix-free iterative method with a physics-informed preconditioner to perform input-output analysis of wavy-wall channel flow without requiring a time stepper. We employ GMRES to iteratively solve the associated systems of linear equations, which requires only the action of the linearized operator and thus avoids explicit matrix formation. Unlike existing matrix-free resolvent analysis using a Laplacian-based preconditioner \citep{brynjell2017computing}, we design a novel preconditioner based on the resolvent operator associated with the streamwise-averaged 1D base flow, which can be applied independently to each streamwise Fourier mode. This preconditioner retains the principal features of the linearized dynamics, including advection by the base flow, base-flow shear, viscous diffusion, and pressure-velocity coupling. Compared with the full linearized dynamics, this preconditioner neglects only the streamwise variation of the base flow and of the volume-penalty mask function; it is therefore exact for flows that are homogeneous in the streamwise direction, such as channel flow between two parallel flat plates.

We first verify the proposed matrix-free input-output analysis on channel flow between parallel flat plates and then apply it to channel flow between streamwise wavy walls. The leading singular value and the associated forcing and response modes obtained with the matrix-free method agree closely with those from the sparse-matrix method. For wavy-wall channel flow on a grid of $N_x\times N_y=170\times170$ points in the streamwise and wall-normal directions, the matrix-free method is about 19 times faster than the sparse-matrix method and requires only about 1.8\% of its memory. With the resolvent-based preconditioner, the number of GMRES iterations per solve is nearly independent of the grid resolution, whereas a Laplacian-based preconditioner requires more than $10^3$ times as many iterations on a $140\times140$ grid. Furthermore, the matrix-free method enables input-output analysis on grids up to $600\times600$, corresponding to $\mathcal{O}(10^6)$ degrees of freedom in the state-space model, which allows us to examine flow between streamwise wavy walls at a higher Reynolds number.

The paper is organized as follows. Section~\ref{sec:lu_resolvent} introduces the problem setup and the spatiotemporal frequency response operator. Section~\ref{sec:sparse_matrix} describes the sparse-matrix method, and Section~\ref{sec:gmres_matrixfree} presents the proposed matrix-free method and the physics-informed preconditioner. Section~\ref{sec:results} evaluates the accuracy and computational cost of the matrix-free method and presents results at a higher Reynolds number enabled by this method. Section~\ref{sec:conclusion} concludes the paper.

\section{Input-output analysis}
\label{sec:lu_resolvent}

\begin{figure}[!htbp]
    \centering

    \begin{minipage}[t]{0.55\linewidth}
        \centering
        \includegraphics[width=\linewidth]{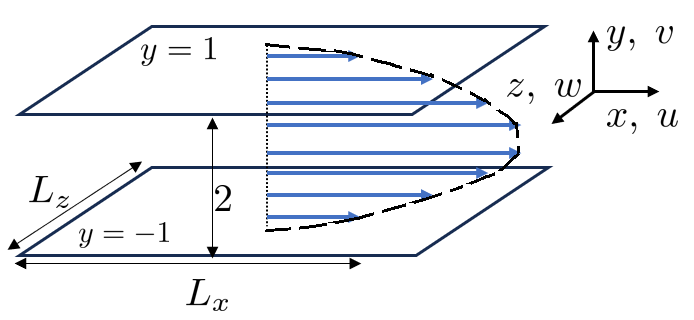}
        \vspace{0ex}
        \small (a)
    \end{minipage}%
    \hfill
    \begin{minipage}[t]{0.44\linewidth}
        \centering
        \includegraphics[width=\linewidth]{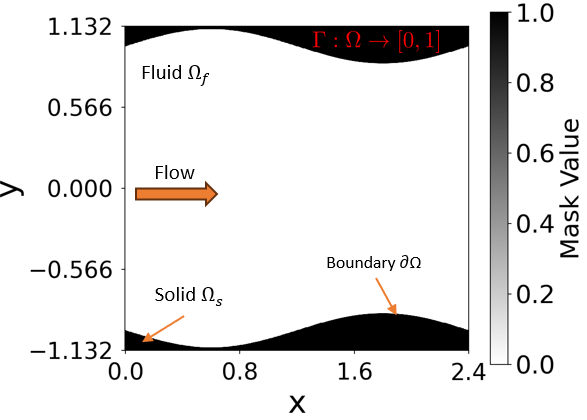}
        \vspace{0ex}
        \small (b)
    \end{minipage}

    \caption{(a) Channel flow between two parallel flat plates (plane Poiseuille flow). (b) Wavy-wall channel flow geometry and the corresponding normalized mask function $\Gamma: \Omega \rightarrow [0,1]$ used in the volume penalty method, with $\Gamma \rightarrow 1$ in the solid region and $\Gamma \rightarrow 0$ in the fluid region.
    }
    \label{fig:poiseuille_vs_wavywall}
\end{figure}

We consider channel flow between two parallel flat plates (figure~\ref{fig:poiseuille_vs_wavywall}(a)) and flow between streamwise wavy walls (figure~\ref{fig:poiseuille_vs_wavywall}(b)), both governed by the incompressible Navier--Stokes (NS) equations. The velocity is decomposed as $\boldsymbol{u}_{\text{tot}}=\boldsymbol{U}(x,y)+\boldsymbol{u}$, where $\boldsymbol{U}(x,y)=[U(x,y),V(x,y),0]^\text{T}$ is a general 2D base flow and $\boldsymbol{u} = [u,v,w]^\text{T}$ is the velocity fluctuation about the base flow, with $u$, $v$, and $w$ denoting the streamwise, wall-normal, and spanwise components, respectively. The pressure is decomposed analogously as $p_{\text{tot}}=P+p$. To evaluate flow sensitivity, we introduce a forcing term $\boldsymbol{f} = [f_x,f_y,f_z]^\text{T}$ in the momentum equation to model external disturbances. Substituting these decompositions into the NS equations and neglecting the nonlinear fluctuation-fluctuation terms yields the linearized governing equations for the fluctuations:
\begin{subequations}
\label{eq:ns_decomposed}
\begin{align}
\partial_t \boldsymbol{u}
+ \boldsymbol{U}{\cdot}\nabla \boldsymbol{u}+\boldsymbol{u}{\cdot}\nabla \boldsymbol{U}
&= -\nabla p
+ \frac{1}{Re}\nabla^{2}\boldsymbol{u} - \frac{\Gamma}{\eta}\,\boldsymbol{u} + \boldsymbol{f},
\label{eq:ns_decomposed_momentum}
\\
\nabla {\cdot}\boldsymbol{u} &= 0.
\label{eq:divergence}
\end{align}
\end{subequations}
Here, $-\Gamma\boldsymbol{u}/\eta$ is a linear volume penalty term that models the solid domain and the solid-fluid interface \cite{george2026biglobal}, where $\Gamma(x,y)$ is the normalized mask function, with $\Gamma(x,y)\rightarrow 0$ in the fluid domain and $\Gamma(x,y)\rightarrow 1$ in the solid domain (figure~\ref{fig:poiseuille_vs_wavywall}(b)). The parameter $\eta$ is a non-dimensional damping time scale that sets the strength of the volume penalty, and $Re$ is the Reynolds number. The fluctuations satisfy periodic boundary conditions in the streamwise and spanwise directions. No-slip conditions at the wall-normal boundaries $\boldsymbol{u}(x,\,y=\pm L_y,\,z,\,t) = \mathbf{0}$ are used for channel flow between parallel flat plates, while for flow between wavy walls, no-slip boundary conditions at the solid-fluid interface are enforced by the volume penalty term \citep{george2026biglobal}. Although the strong damping term $-\Gamma \boldsymbol{u}/\eta$ will automatically enforce $\boldsymbol{u}(x,\,y=\pm L_y,\,z,\,t) = \mathbf{0}$ for the wavy-wall channel flow case, we still implement this boundary condition $\boldsymbol{u}(x,\,y=\pm L_y,\,z,\,t) = \mathbf{0}$ so that our proposed framework can be easily modified for the situation with 2D base flow and parallel flat plate geometry with $\Gamma=0$, e.g., analyzing secondary 2D flow within channel flow configuration.

Applying the Fourier transform $\widehat{\psi}(x,y;k_z,\omega) := \iint_{-\infty}^{\infty} \psi(x,y,z,t)\, e^{-\text{i}(k_z z + \omega t)}\,{d}z\,{d}t$, with spanwise wavenumber $k_z$ and temporal frequency $\omega$, we can write equation~\eqref{eq:ns_decomposed} as the input-output system
\begin{equation}
\text{i}\omega\mathcal{E}\boldsymbol{\Psi} = \mathcal{A}\boldsymbol{\Psi} + \mathcal{B}\widehat{\boldsymbol{f}}, \qquad
\widehat{\boldsymbol{u}} = \mathcal{C}\,\boldsymbol{\Psi},
\label{eq:io_system}
\end{equation}
where $\boldsymbol{\Psi} = [\widehat{u}, \widehat{v}, \widehat{w}, \widehat{p}]^\mathrm{T}$ is the state vector and $\widehat{\boldsymbol{u}}=[\widehat{u}, \widehat{v}, \widehat{w}]^\text{T}$ is the output. The operator $\mathcal{A}$ is
\begin{equation}
\setlength{\arraycolsep}{5pt}
\mathcal{A} =
\begin{bmatrix}
\mathcal{R} - \partial_xU & -\partial_y U & 0 & -\partial_x \\
-\partial_x V & \mathcal{R} - \partial_yV & 0 & -\partial_y \\
0 & 0 & \mathcal{R} & -\text{i}k_z \\
\partial_x & \partial_y & \text{i}k_z & 0
\end{bmatrix},
\label{eq:Streamwise_A}
\end{equation}
where $\mathcal{R} = -U \partial_x -V \partial_y + \frac{1}{Re}(\partial_{xx}+\partial_{yy}-k_z^2) - \frac{\Gamma}{\eta}$. The operators $\mathcal{B}$, $\mathcal{C}$, and $\mathcal{E}$ are $\mathcal{B}=\begin{bmatrix}\mathcal{I}_{3\times 3} \\ 0_{1\times 3}\end{bmatrix}$, $\mathcal{C}=\begin{bmatrix}\mathcal{I}_{3\times 3} & 0_{3\times 1}\end{bmatrix}$, and $\mathcal{E}=\text{diag}(\mathcal{I}_{3\times 3},0)$, where $\text{diag}(\cdot)$ denotes a block-diagonal operator, $\mathcal{I}_{3\times 3}$ is the identity, and $0_{1\times 3}$ and $0_{3\times 1}$ are zero matrices of the indicated sizes.

\begin{figure}[!htbp]
    \centering
    \includegraphics[width=0.9\linewidth]{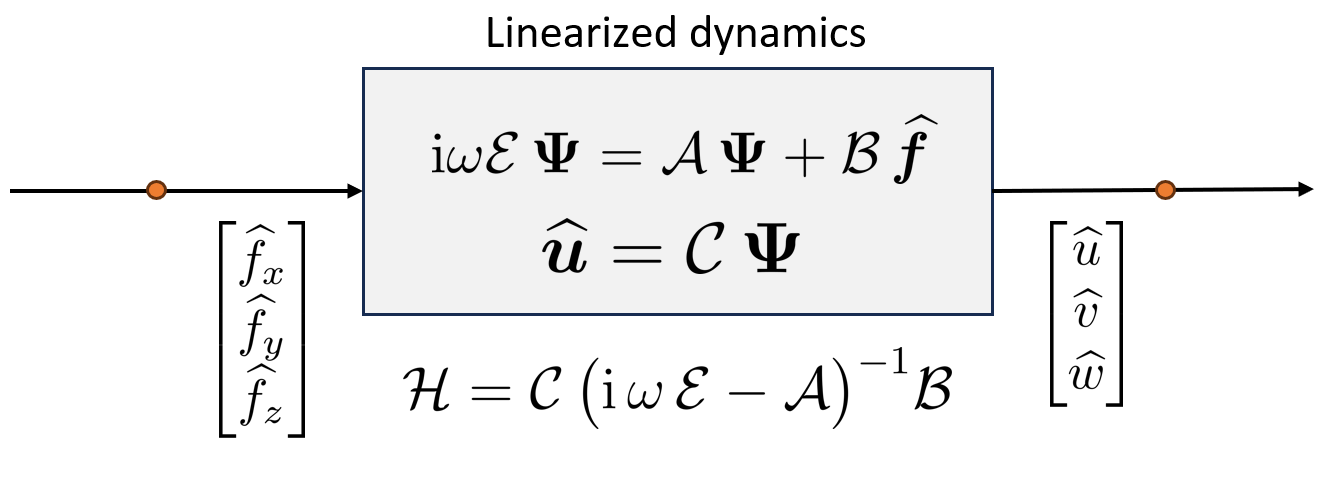}
    \vspace{-3ex}
    \caption{Input-output analysis with the spatiotemporal frequency response operator $\mathcal{H}$ that maps the input forcing $\boldsymbol{\widehat{f}}$ to the output velocity $\boldsymbol{\widehat{u}}$. }
    \label{fig:input-output analysis}
    \vspace{-2ex}
\end{figure}

At each spatiotemporal frequency $(k_z,\omega)$, the spatiotemporal frequency response operator $\mathcal{H}$ maps the input forcing $\widehat{\boldsymbol{f}}$ to the output velocity $\widehat{\boldsymbol{u}}$ (figure~\ref{fig:input-output analysis}):
\begin{equation}
\widehat{\boldsymbol{u}}(x,y;k_z,\omega) = \mathcal{H}\,\widehat{\boldsymbol{f}}(x,y;k_z,\omega), \qquad
\mathcal{H}(k_z,\omega) = \mathcal{C} (\text{i} \omega \mathcal{E} - \mathcal{A})^{-1} \mathcal{B},
\label{eq:H}
\end{equation}
where $\mathcal{H}$ involves the differential operators $\partial_x$, $\partial_{xx}$, $\partial_y$, and $\partial_{yy}$ through $\mathcal{A}$. The goal of the input-output analysis is to obtain the leading singular value $\sigma$ of $\mathcal{H}$ (the input-output amplification), together with the associated right singular vector (forcing mode) and left singular vector (response mode).

\section{Sparse-matrix-based input-output analysis}
\label{sec:sparse_matrix}

This section describes the sparse-matrix-based input-output analysis \cite{george2026biglobal}, which serves as the benchmark for the accuracy and computational efficiency of the proposed matrix-free method. Because the base flow depends on both $x$ and $y$, we discretize the streamwise and wall-normal directions with $N_x$ and $N_y$ grid points, respectively. Throughout this paper, calligraphic symbols (e.g., $\mathcal{A}$, $\mathcal{H}$) denote continuous operators, and bold upright symbols (e.g., $\mathbf{A}$, $\mathbf{H}$) denote their discretized matrices. Likewise, bold italic symbols (e.g., $\widehat{\boldsymbol{u}}$, $\widehat{\boldsymbol{f}}$) denote continuous vector fields and bold upright symbols (e.g., $\widehat{\mathbf{u}}$, $\widehat{\mathbf{f}}$) denote their discretized vectors; the state vector $\boldsymbol{\Psi}$ denotes both the continuous state and its discretization. The derivative $\partial_x$ is discretized by the Fourier differentiation matrix $\mathbf{d}_x\in \mathbb{R}^{N_x\times N_x}$ obtained from the \texttt{fourdif} function, and $\partial_y$ is discretized by the Chebyshev differentiation matrix $\mathbf{d}_y\in \mathbb{R}^{N_y\times N_y}$ obtained from the \texttt{chebdif} function \cite{weideman2000matlab}. The second-order differentiation matrices $\mathbf{d}_{xx}$ and $\mathbf{d}_{yy}$ are obtained from the same functions.

To construct the corresponding differentiation matrices $\mathbf{D}_x, \mathbf{D}_y\in \mathbb{R}^{N_xN_y\times N_xN_y}$ on the 2D tensor-product grid \cite{trefethen2000spectral,julien2009efficient,george2026biglobal}, we arrange a discretized field, e.g., $v(x_i,y_j)$, into the matrix
\begin{equation}
    \mathbf{v}=\begin{bmatrix}
        v(x_1,y_1) & v(x_2, y_1) & \cdots & v(x_{N_x}, y_1)\\
        v(x_1,y_2) & v(x_2, y_2) & \cdots & v(x_{N_x}, y_2)\\
        \vdots & \vdots & \ddots & \vdots \\
        v(x_1, y_{N_y}) & v(x_2,y_{N_y}) & \cdots & v(x_{N_x},y_{N_y})
    \end{bmatrix}.
    \label{eq:v_matrix}
\end{equation}
Differentiation in $y$ and $x$ then corresponds to $\mathbf{d}_y\mathbf{v}$ and $(\mathbf{d}_x\mathbf{v}^\text{T})^\text{T}= \mathbf{v}\mathbf{d}_x^\text{T}$, respectively. To assemble the discretized operators, we vectorize $\mathbf{v}$ column-wise, denoted as $\text{vec}(\mathbf{v})$, and use the identity $(\mathbf{F}\otimes \mathbf{G})\,\text{vec}(\mathbf{v})=\text{vec}(\mathbf{G}\mathbf{v}\mathbf{F}^{\text{T}})$, where $\otimes$ denotes the Kronecker product, to obtain
\begin{subequations}
\begin{align}
    \text{vec}(\mathbf{d}_y\mathbf{v}) &= \text{vec}(\mathbf{d}_y\mathbf{v}\mathbf{I}_x)=(\mathbf{I}_x \otimes \mathbf{d}_y)\,\text{vec}(\mathbf{v}),\\
    \text{vec}(\mathbf{v}\mathbf{d}_x^\text{T}) &= \text{vec}(\mathbf{I}_y\mathbf{v}\mathbf{d}_x^\text{T})=(\mathbf{d}_x\otimes \mathbf{I}_y)\,\text{vec}(\mathbf{v}),
\end{align}
\end{subequations}
where $\mathbf{I}_x \in \mathbb{R}^{N_x\times N_x}$ and $\mathbf{I}_y\in \mathbb{R}^{N_y\times N_y}$ are identity matrices. The 2D differentiation matrices are therefore
\begin{equation}
\mathbf{D}_y=\mathbf{I}_x\otimes \mathbf{d}_y,\qquad \mathbf{D}_x=\mathbf{d}_x\otimes \mathbf{I}_y,
\label{eq:first_order_diff_matrix}
\end{equation}
with the explicit block structure
\begin{equation}
\mathbf{I}_x \otimes \mathbf{d}_y
=
\begin{bmatrix}
 \mathbf{d}_y & 0 & \cdots & 0 \\
0 & \mathbf{d}_y & \cdots & 0 \\
\vdots & \vdots & \ddots & \vdots \\
0 & 0 & \cdots & \mathbf{d}_y
\end{bmatrix},
\qquad
\mathbf{d}_x\otimes \mathbf{I}_y
=
\begin{bmatrix}
d_{11} \mathbf{I}_y & d_{12} \mathbf{I}_y & \cdots & d_{1N_x} \mathbf{I}_y \\
d_{21} \mathbf{I}_y & d_{22} \mathbf{I}_y & \cdots & d_{2N_x} \mathbf{I}_y \\
\vdots & \vdots & \ddots & \vdots \\
d_{N_x 1} \mathbf{I}_y & d_{N_x 2} \mathbf{I}_y & \cdots & d_{N_x N_x} \mathbf{I}_y
\end{bmatrix},
\label{eq:kron_structure}
\end{equation}
where $d_{ij}$ denotes the $(i,j)$ entry of $\mathbf{d}_x$. The second-order differentiation matrices $\mathbf{D}_{xx}=\mathbf{d}_{xx}\otimes\mathbf{I}_y$ and $\mathbf{D}_{yy}=\mathbf{I}_x\otimes\mathbf{d}_{yy}$ are constructed in the same manner. Because the spectral differentiation matrices $\mathbf{d}_x$ and $\mathbf{d}_y$ are dense, each row of $\mathbf{D}_x$ and $\mathbf{D}_y$ contains $N_x$ and $N_y$ nonzero entries, respectively; the discretized linearized operator is therefore sparse, but with $\mathcal{O}(N_x+N_y)$ nonzero entries per row.

Substituting these matrices into equation~\eqref{eq:Streamwise_A} yields the discretized operator $\mathbf{L}=\text{i}\omega\mathbf{E}-\mathbf{A}\in\mathbb{C}^{4N\times 4N}$ with $N=N_xN_y$, together with the discretized input and output matrices $\mathbf{B}$ and $\mathbf{C}$. The no-slip conditions are imposed by replacing the rows of the $\mathbf{L}$ and $\mathbf{B}$ matrices associated with the velocity components at $y=\pm L_y$ with the corresponding boundary conditions. The discretized frequency response operator is then $\mathbf{H}=\mathbf{C}\mathbf{L}^{-1}\mathbf{B}\in \mathbb{C}^{3N\times 3N}$.

Following \citet{george2026biglobal}, we assemble $\mathbf{D}_x$, $\mathbf{D}_y$, $\mathbf{L}$, $\mathbf{B}$, and $\mathbf{C}$ as sparse matrices in MATLAB and compute the LU factorization of $\mathbf{L}$ once for each $(k_z,\omega)$ pair using MATLAB's \texttt{decomposition} function (see the code in \cite{george2026periodichillcode}). The MATLAB command \texttt{svds} \cite{baglama2005augmented} is then used to compute only the leading singular value and the associated singular vectors. This command requires only the actions of $\mathbf{H}$ and of its complex conjugate transpose $\mathbf{H}^*$ on a vector (e.g., $\widehat{\mathbf{f}}\rightarrow\mathbf{H}\widehat{\mathbf{f}}$), which we supply through a function handle without explicitly forming $\mathbf{H}$. Specifically, we first compute the vector $\mathbf{B}\widehat{\mathbf{f}}$, then solve $\mathbf{L}\boldsymbol{\Psi}=\mathbf{B}\widehat{\mathbf{f}}$ by forward and backward substitution with the stored LU factors, and finally obtain $\mathbf{H}\widehat{\mathbf{f}}=\mathbf{C}\boldsymbol{\Psi}$. The action of $\mathbf{H}^*=\mathbf{B}^*(\mathbf{L}^*)^{-1}\mathbf{C}^*$ is evaluated in the same way, using the conjugate transposes of the same LU factors. Each action requires only one forward and one backward substitution on a single vector $\mathbf{B}\widehat{\mathbf{f}}$, which is much cheaper than computing $\mathbf{L}^{-1}\mathbf{B}$, where the substitutions must be repeated for all $3N$ columns of $\mathbf{B}$. The essentially full matrices $\mathbf{L}^{-1}\mathbf{B}\in\mathbb{C}^{4N\times 3N}$ and $\mathbf{H}\in\mathbb{C}^{3N\times 3N}$ are never formed, and the memory requirement is mainly set by the fill-in of the LU factors. For the spectral discretization used here, however, the dense 1D differentiation matrices $\mathbf{d}_x$ and $\mathbf{d}_y$ make the LU factors nearly full, so their memory still grows approximately as $\mathcal{O}(N^2)$. 

Singular values are computed with respect to the kinetic-energy inner product, which is approximated using uniform (Fourier) quadrature weights in $x$ and Clenshaw--Curtis (Chebyshev) quadrature weights in $y$ \citep{trefethen2000spectral}, collected in the diagonal matrix $\mathbf{W}$. With these weights, the weighted vector inner product approximates the continuous integral over $x$ and $y$, i.e., $\widehat{\mathbf{u}}^*\mathbf{W}\widehat{\mathbf{u}}\approx\iint \widehat{\boldsymbol{u}}^*\widehat{\boldsymbol{u}}\,\mathrm{d}x\,\mathrm{d}y$, where $\widehat{\mathbf{u}}$ is the discretization of $\widehat{\boldsymbol{u}}$. The SVD is therefore applied to $\mathbf{W}^{1/2}\mathbf{H}\mathbf{W}^{-1/2}$, and the forcing and response modes are obtained by multiplying the corresponding right and left singular vectors by $\mathbf{W}^{-1/2}$.

\section{Matrix-free input-output analysis}
\label{sec:gmres_matrixfree}

To avoid the memory-intensive assembly of the 2D differentiation matrices in equation~\eqref{eq:first_order_diff_matrix}, we propose a matrix-free formulation in which the action of the frequency response operator, $\widehat{\mathbf{f}}\rightarrow\mathbf{H}\widehat{\mathbf{f}}$, is evaluated directly using the 1D differentiation matrices (e.g., $\mathbf{d}_x$ and $\mathbf{d}_y$) without explicitly forming $\mathbf{H}$. Here, \emph{matrix-free} means that the 2D differentiation matrices $\mathbf{D}_x$ and $\mathbf{D}_y$ in equation~\eqref{eq:first_order_diff_matrix} are never formed; only the 1D matrices $\mathbf{d}_x$, $\mathbf{d}_{xx}$, $\mathbf{d}_y$, and $\mathbf{d}_{yy}$ are stored. For a field arranged as the matrix $\mathbf{v}$ in equation~\eqref{eq:v_matrix}, the products $\mathbf{D}_y\,\text{vec}(\mathbf{v})$ and $\mathbf{D}_x\,\text{vec}(\mathbf{v})$ are evaluated as $\mathbf{d}_y\mathbf{v}$ and $\mathbf{v}\mathbf{d}_x^{\text{T}}$, respectively, which requires $\mathcal{O}(N_y^2N_x)$ and $\mathcal{O}(N_x^2N_y)$ operations and no storage beyond the 1D matrices.

Unlike eigenvalue computations, a matrix-free singular value decomposition also requires the action of the adjoint frequency response operator $\mathcal{H}^\dagger$. Because $\mathbf{L}$ is never formed in the matrix-free framework, its conjugate transpose is not directly available. We therefore adopt a continuous-adjoint strategy: we first derive $\mathcal{H}^\dagger$ as a continuous operator and then discretize its action $\widehat{\boldsymbol{f}}^\dagger\rightarrow \mathcal{H}^\dagger\widehat{\boldsymbol{f}}^\dagger$. The adjoint momentum and continuity equations are \cite{biau2016transient,parker2021optimal}
\begin{subequations}
\label{eq:adjoint_vector}
\begin{align}
-\partial_t \boldsymbol{u}^\dagger
- \boldsymbol{U}{\cdot}\nabla\boldsymbol{u}^\dagger
+ \boldsymbol{u}^\dagger{\cdot} (\nabla\boldsymbol{U})^\text{T}
&= -\nabla p^\dagger
+ \frac{1}{Re}\nabla^{2}\boldsymbol{u}^\dagger
- \frac{\Gamma}{\eta}\,\boldsymbol{u}^\dagger+\boldsymbol{f}^\dagger,
\label{eq:adjoint_vector_momentum}
\\
\nabla{\cdot}\boldsymbol{u}^\dagger &= 0,
\label{eq:adjoint_vector_div}
\end{align}
\end{subequations}
where the adjoint velocity $\boldsymbol{u}^\dagger$ satisfies $\boldsymbol{u}^\dagger(x,\,y=\pm L_y,\,z,\,t) = \mathbf{0}$ and periodic boundary conditions in the streamwise and spanwise directions.
This adjoint is defined with respect to the inner product $\langle \boldsymbol{a},\boldsymbol{b}\rangle=\iiint \boldsymbol{a}^{*}\boldsymbol{b}\,\mathrm{d}x\,\mathrm{d}y\,\mathrm{d}z$, where the superscript $*$ denotes the complex conjugate transpose. For the Fourier-transformed fields at each $(k_z,\omega)$, the corresponding inner product is $\langle \widehat{\boldsymbol{a}},\widehat{\boldsymbol{b}}\rangle=\iint \widehat{\boldsymbol{a}}^{*}\widehat{\boldsymbol{b}}\,\mathrm{d}x\,\mathrm{d}y$, which is the kinetic-energy inner product used for the singular values in Section~\ref{sec:sparse_matrix}.
Applying the Fourier transform in $z$ and $t$ yields the adjoint input-output relation $\widehat{\boldsymbol{u}}^\dagger=\mathcal{H}^\dagger \widehat{\boldsymbol{f}}^\dagger$ with $\mathcal{H}^\dagger=\mathcal{B}^\dagger (-\text{i}\omega \mathcal{E}-\mathcal{A}^\dagger)^{-1}\mathcal{C}^\dagger$, where $\mathcal{B}^\dagger=\mathcal{C}$, $\mathcal{C}^\dagger=\mathcal{B}$, and
\begin{equation}
\setlength{\arraycolsep}{5pt}
\mathcal{A}^\dagger =
\begin{bmatrix}
\mathcal{R}^\dagger - \partial_xU & -\partial_x V & 0 & -\partial_x \\
-\partial_y U & \mathcal{R}^\dagger - \partial_y V & 0 & -\partial_y \\
0 & 0 & \mathcal{R}^\dagger & -\text{i}k_z \\
\partial_x & \partial_y & \text{i}k_z & 0
\end{bmatrix},
\label{eq:Streamwise_A_adjoint}
\end{equation}
with $\mathcal{R}^\dagger= U\partial_x +V\partial_y + \frac{1}{Re} (\partial_{xx}+\partial_{yy}-k_z^2) - \frac{\Gamma}{\eta}$. The MATLAB command \texttt{svds} requires the complex conjugate transpose $\mathbf{H}^*$ of the discretized forward operator $\mathbf{H}$, and thus, the discretization of the continuous adjoint operator $\mathcal{H}^\dagger$ will only approximate $\mathbf{H}^*$ up to discretization error.

The main computational challenge in evaluating the actions of $\mathcal{H}$ and $\mathcal{H}^\dagger$ is the inversion. We write the forward operator as $\mathcal{H} = \mathcal{C}\mathcal{L}^{-1}\mathcal{B}$ with $\mathcal{L} = \text{i}\omega \mathcal{E} - \mathcal{A}$, and the adjoint operator as $\mathcal{H}^\dagger = \mathcal{B}^\dagger(\mathcal{L}^{\dagger})^{-1}\mathcal{C}^\dagger$ with $\mathcal{L}^\dagger = -\text{i}\omega \mathcal{E} - \mathcal{A}^\dagger$. To avoid explicitly storing and inverting their discretizations $\mathbf{L}$ and $\mathbf{L}^\dagger$, as well as the large memory requirement of LU factorization, we solve the linear systems $\mathbf{L}\boldsymbol{\Psi} =\mathbf{B}\widehat{\mathbf{f}}$ and $\mathbf{L}^\dagger \boldsymbol{\Psi}^\dagger=\mathbf{C}^\dagger\widehat{\mathbf{f}}^\dagger$ iteratively using GMRES \cite{saad1986gmres} through the MATLAB function \texttt{gmres}. This requires only functions that return the actions $\boldsymbol{\Psi}\rightarrow\mathbf{L}\boldsymbol{\Psi}$ and $\boldsymbol{\Psi}^\dagger\rightarrow\mathbf{L}^\dagger\boldsymbol{\Psi}^\dagger$. The no-slip conditions are imposed in these actions by the same row replacement as in the sparse-matrix method. We set the \texttt{restart} parameter to 250 (i.e., \texttt{gmres} performs up to 250 inner iterations per outer iteration) and set the tolerance on the relative residual of the left-preconditioned system (\texttt{tol} parameter) to $10^{-7}$. Throughout this paper, the number of inner iterations of a GMRES solve refers to the total number of iterations summed over all outer iterations (restart cycles). 

The leading singular value and the associated singular vectors are computed with the MATLAB function \texttt{svds}, supplied with function handles that return the forward and adjoint actions, with quadrature weights applied consistently with Section~\ref{sec:sparse_matrix}. For the matrix-free method, we use a subspace dimension of 8 and a tolerance of $10^{-3}$; selected results (the $N_x\times N_y=140\times 140$ wavy-wall channel flow case) computed with a subspace dimension of 30 and a tolerance of $10^{-5}$ give the same singular value, forcing mode, and response mode. The sparse-matrix method uses the same quadrature weights but the default \texttt{svds} settings (a tolerance of $10^{-10}$ and a subspace dimension of 15), because it serves as the reference solution for validating the accuracy of the matrix-free method. These tighter settings have little effect on its cost at large grid sizes, which is dominated by the LU factorization performed once for each $(k_z,\omega)$ (Section~\ref{sec:results_wavywall}). Compared with the sparse-matrix method, the matrix-free method thus differs in three respects: the \texttt{svds} settings, the treatment of the adjoint (continuous versus discrete), and how the linear systems are solved (preconditioned GMRES versus LU factorization).

\vspace{-1ex}
\subsection{Preconditioner based on the resolvent operator with streamwise-averaged base flows}
\label{sec:resolvent_preconditioner}
\vspace{-1ex}

The convergence rate of GMRES depends strongly on the preconditioner. We precondition the forward and adjoint GMRES solves with the resolvent operator associated with the streamwise-averaged base flow, applied independently to each streamwise Fourier mode. This choice is motivated by the fact that, when the base flow is homogeneous in the streamwise direction (e.g., channel flow between parallel flat plates), a Fourier transform in $x$ decouples the streamwise wavenumbers, so that the full problem reduces to a set of independent and much smaller problems, one for each streamwise wavenumber $k_x$.

The preconditioner approximately solves $\mathbf{L}\boldsymbol{\Psi}=\mathbf{r}$ and $\mathbf{L}^{\dagger}\boldsymbol{\Psi}^\dagger=\mathbf{r}^\dagger$ for a given right-hand side. Its action on a vector $\mathbf{r}$ consists of three steps: (i) a Fourier transform of $\mathbf{r}$ in $x$; (ii) for each streamwise wavenumber $k_x$, multiplication of the corresponding Fourier coefficient by the precomputed $\mathbf{P}_{k_x}^{-1}$ (or $(\mathbf{P}_{k_x}^\dagger)^{-1}$ for the adjoint); and (iii) an inverse Fourier transform in $x$. For the forward problem, we define $\mathcal{P}_{k_x} = \text{i}\omega \mathcal{E} - \widetilde{\mathcal{A}}_{k_x}$ with
\begin{equation}
\setlength{\arraycolsep}{5pt}
\widetilde{\mathcal{A}}_{k_x}
=
\begin{bmatrix}
\widetilde{\mathcal{R}}_{k_x} & -\partial_y\overline{U} & 0 & -\mathrm{i}k_x \\
0 & \widetilde{\mathcal{R}}_{k_x}-\partial_y\overline{V} & 0 & -\partial_{y} \\
0 & 0 & \widetilde{\mathcal{R}}_{k_x} & -\mathrm{i}k_z \\
\mathrm{i}k_x & \partial_{y} & \mathrm{i}k_z & 0
\end{bmatrix},
\label{eq:forward_1dresolvent_preconditioner}
\end{equation}
where $\widetilde{\mathcal{R}}_{k_x} = -\text{i}k_x\overline{U} -\overline{V}\partial_y +\frac{1}{Re}\left[\partial_{yy}-(k_x^2+k_z^2)\right] -\frac{\overline{\Gamma}}{\eta}$. Here, the overline denotes streamwise averaging: $\mathcal{P}_{k_x}$ approximates $\mathcal{L}$ at each $k_x$ by replacing the base flow $[U(x,y),V(x,y),0]$ and the mask function $\Gamma(x,y)$ with their streamwise averages, and the streamwise averages of $\partial_x U$ and $\partial_x V$ vanish owing to periodicity in $x$. As a result, the discretization of $\mathcal{P}_{k_x}$ involves only the 1D wall-normal differentiation matrices $\mathbf{d}_y$ and $\mathbf{d}_{yy}$, yielding $\mathbf{P}_{k_x}\in \mathbb{C}^{4N_y\times 4N_y}$, which can be inverted directly at a much lower cost than solving the system associated with $\mathbf{L}\in \mathbb{C}^{4N_xN_y\times 4N_xN_y}$. The no-slip boundary condition $\boldsymbol{u}(y=\pm L_y)=\boldsymbol{0}$ is imposed on $\mathbf{P}_{k_x}$ for each Fourier mode. Similarly, we define $\mathcal{P}_{k_x}^\dagger= -\text{i}\omega \mathcal{E} - \widetilde{\mathcal{A}}_{k_x}^\dagger$ to approximate $\mathcal{L}^\dagger$ at each Fourier mode, with
\begin{equation}
\setlength{\arraycolsep}{5pt}
\widetilde{\mathcal{A}}_{k_x}^{\dagger}
=
\begin{bmatrix}
\widetilde{\mathcal{R}}_{k_x}^{\dagger} & 0 & 0 & -\mathrm{i}k_x \\
-\partial_y\overline{U} & \widetilde{\mathcal{R}}_{k_x}^{\dagger}-\partial_y\overline{V} & 0 & -\partial_{y} \\
0 & 0 & \widetilde{\mathcal{R}}_{k_x}^{\dagger} & -\mathrm{i}k_z \\
\mathrm{i}k_x & \partial_{y} & \mathrm{i}k_z & 0
\end{bmatrix},
\label{eq:adjoint_1dresolvent_preconditioner}
\end{equation}
where $\widetilde{\mathcal{R}}^\dagger_{k_x} = \text{i}k_x\overline{U} +\overline{V}\partial_y +\frac{1}{Re}\left[\partial_{yy}-(k_x^2+k_z^2)\right] -\frac{\overline{\Gamma}}{\eta}$. The inverses of $\mathbf{P}_{k_x}$ and $\mathbf{P}^\dagger_{k_x}$ are computed with the MATLAB function \texttt{inv} for all $k_x$ and then stored for use within the forward and adjoint GMRES iterations. Storing these preconditioners will require $2N_x(4N_y)^2$ complex entries. 

Simpler preconditioners that retain only the highest-order derivative terms, such as Laplacian-based preconditioners, have been widely used \cite{brynjell2017computing,wen2018inclined}:
\begin{align}
\mathcal{P}_{k_x,\text{lap}}=\mathcal{P}_{k_x,\text{lap}}^\dagger=\text{blkdiag}(\widetilde{\nabla}^2,\widetilde{\nabla}^2,\widetilde{\nabla}^2,\mathcal{I})
\label{eq:laplacian_preconditioner}
\end{align}
with $\widetilde{\nabla}^2=\partial_{yy}-(k_x^2+k_z^2)$. Compared with Laplacian-based preconditioners $\mathcal{P}_{k_x,\text{lap}}$ and $\mathcal{P}_{k_x,\text{lap}}^\dagger$, our physics-informed resolvent-based preconditioners $\mathcal{P}_{k_x}$ and $\mathcal{P}_{k_x}^\dagger$ retain advection by the streamwise-averaged base flow, base-flow shear, viscous diffusion, and pressure-velocity coupling. Compared with $\mathcal{L}$ and $\mathcal{L}^\dagger$, the preconditioners $\mathcal{P}_{k_x}$ and $\mathcal{P}^\dagger_{k_x}$ neglect only the streamwise variation of the base flow and that of the mask function, and are therefore exact for flows that are homogeneous in the streamwise direction, e.g., channel flow between parallel flat plates. Inverting and storing $\mathbf{P}_{k_x}$ is more expensive than inverting and storing the discretized matrix of the Laplacian-based preconditioner, because $\mathbf{P}_{k_x}$ couples the four state variables and is of size $4N_y\times 4N_y$ rather than $N_y\times N_y$, i.e., 16 times larger per Fourier mode. However, because resolvent-based preconditioners are much closer to the actual linear operators $\mathbf{L}$ and $\mathbf{L}^\dagger$ we intend to invert, using resolvent-based preconditioners is expected to reduce the number of GMRES iterations substantially, as demonstrated in Section~\ref{sec:results}.

\section{Results and discussion}
\label{sec:results}

We compare the sparse-matrix and matrix-free input-output analyses for (a) channel flow between parallel flat plates and (b) channel flow between streamwise wavy walls (figure~\ref{fig:poiseuille_vs_wavywall}). To assess the accuracy of the matrix-free method, we define its relative errors with respect to the sparse-matrix method as
\begin{equation}
\varepsilon_\phi
=
\frac{\left\| \phi_{\text{matrix-free}} - \phi_{\text{sparse-matrix}} \right\|_2}
{\left\| \phi_{\text{sparse-matrix}} \right\|_2},
\qquad
\phi \in \{\sigma,\;\widehat{\mathbf{f}},\;\widehat{\mathbf{u}}\},
\label{eq:rel_err_combined}
\end{equation}
where the subscripts $\sigma$, $\widehat{\mathbf{f}}$, and $\widehat{\mathbf{u}}$ denote the leading singular value, the forcing mode, and the response mode, respectively. Here, $\|\cdot \|_2$ refers to the vector Euclidean norm for discretized forcing and response modes weighted by $\mathbf{W}^\frac{1}{2}$, computed after aligning their arbitrary complex phase.

\vspace{0ex}
\subsection{Channel flow between parallel flat plates}
\label{sec:results_channelflow}
\vspace{0ex}

We first consider plane Poiseuille flow between two parallel flat plates (figure~\ref{fig:poiseuille_vs_wavywall}(a)), for which the volume penalty term vanishes ($\Gamma=0$). Lengths are normalized by the channel half-height $h$, and velocities are normalized by the centerline velocity $U_0$, so that the Reynolds number is $Re = U_0 h/\nu$, where $\nu$ is the kinematic viscosity. Under this normalization, $y\in [-1,1]$ with $L_y=1$, and the laminar base flow is $\boldsymbol{U}(y)=[1-y^2,0,0]^\text{T}$. The streamwise domain is chosen as $L_x=2\pi$. Because this base flow is homogeneous in the streamwise direction and $\Gamma=0$, the preconditioner is exact, and GMRES converges in a single inner iteration. In this case, applying the preconditioner is equivalent to solving the linear system exactly, and the matrix-free method reduces to the classical input-output (resolvent) analysis of channel flow between parallel flat plates, in which the streamwise Fourier modes decouple. We nevertheless retain the GMRES solver so that channel flow is computed with exactly the same algorithm as the wavy-wall channel flow case. Convergence of the GMRES solver in a single iteration then also verifies that the matrix-free action of $\mathbf{L}$ and the preconditioner $\mathbf{P}_{k_x}$ are consistent discretizations of the same operator. The flat plate channel-flow results here therefore primarily serve to verify the implementation accuracy, whereas the computational performance of the method with an approximate preconditioner is assessed in Section~\ref{sec:results_wavywall} for flow between wavy walls.

\begin{figure}[!htbp]
    \centering
    \subfloat[]{%
        \includegraphics[width=0.48\linewidth]{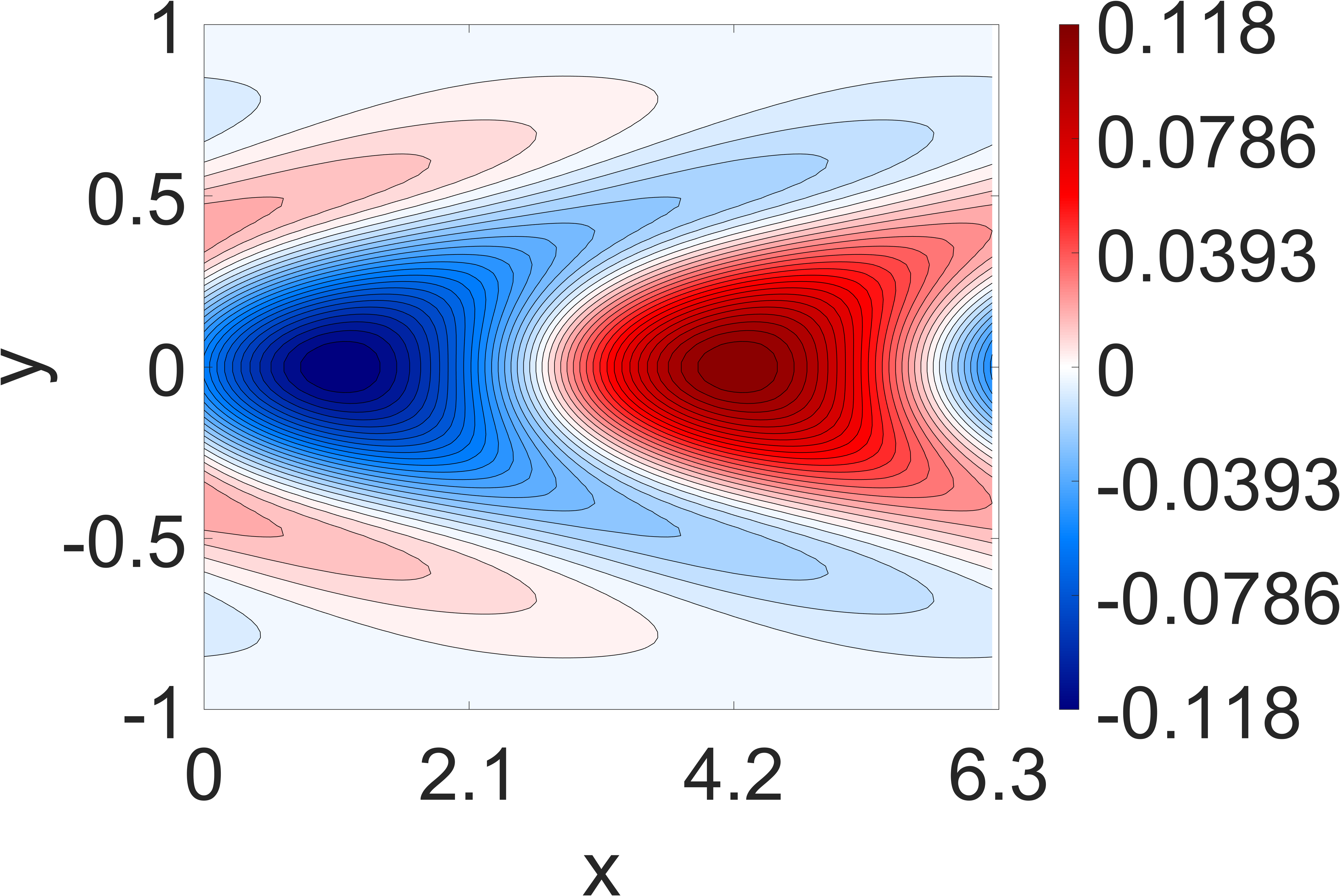}%
    }
    \hfill
    \subfloat[]{%
        \includegraphics[width=0.48\linewidth]{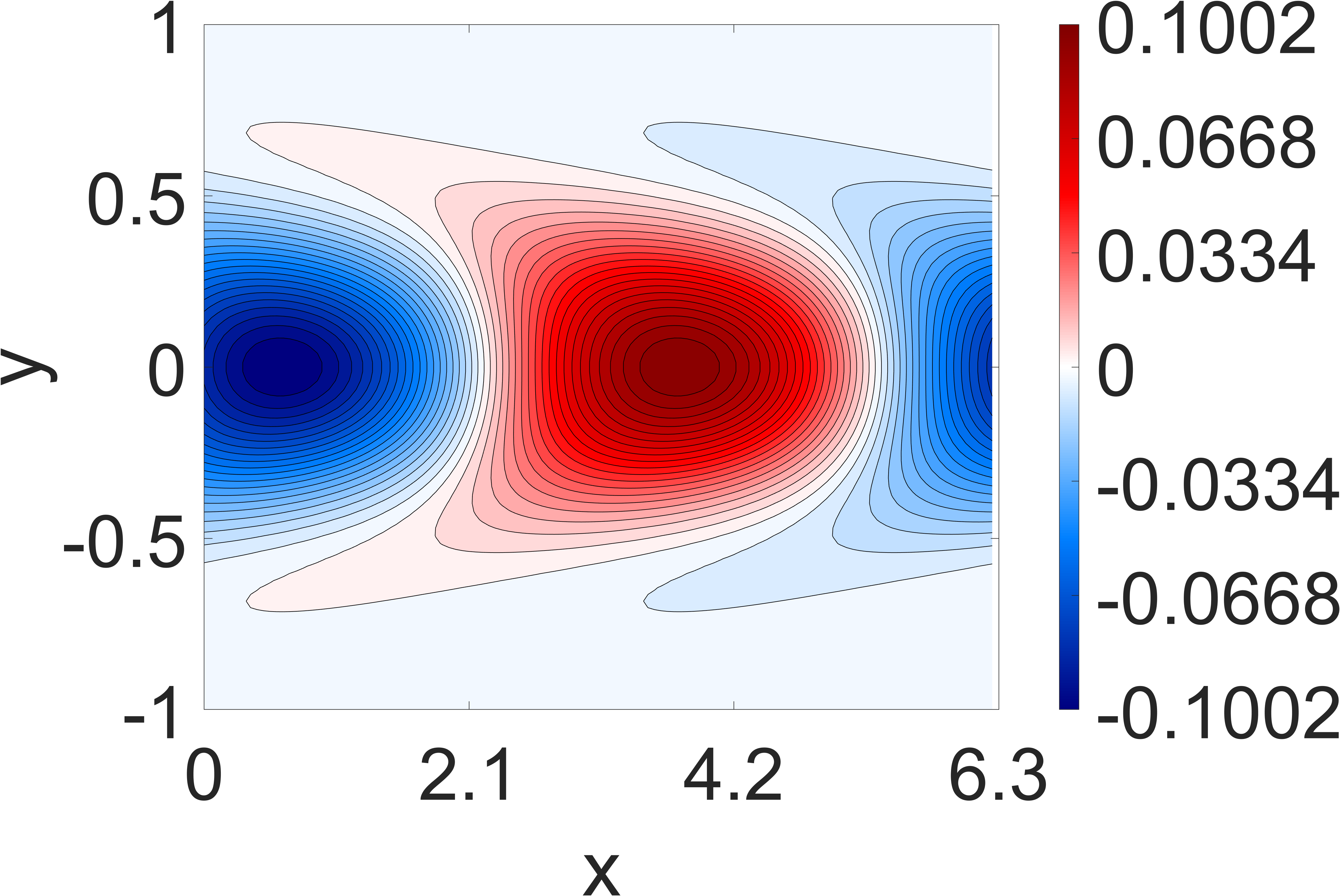}%
    }
    \vspace{-2ex}
    \subfloat[]{%
        \includegraphics[width=0.48\linewidth]{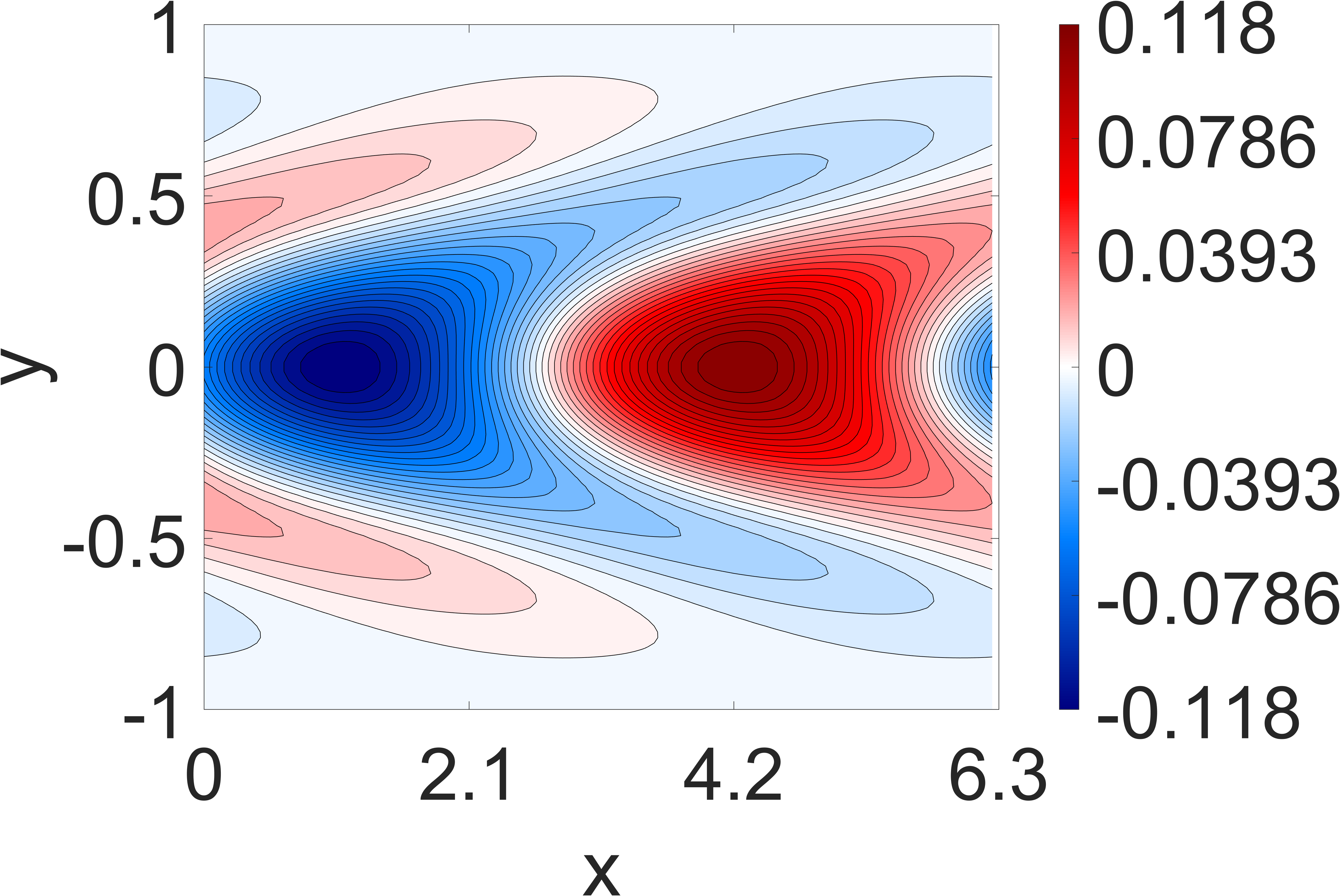}%
    }
    \hfill
    \subfloat[]{%
        \includegraphics[width=0.48\linewidth]{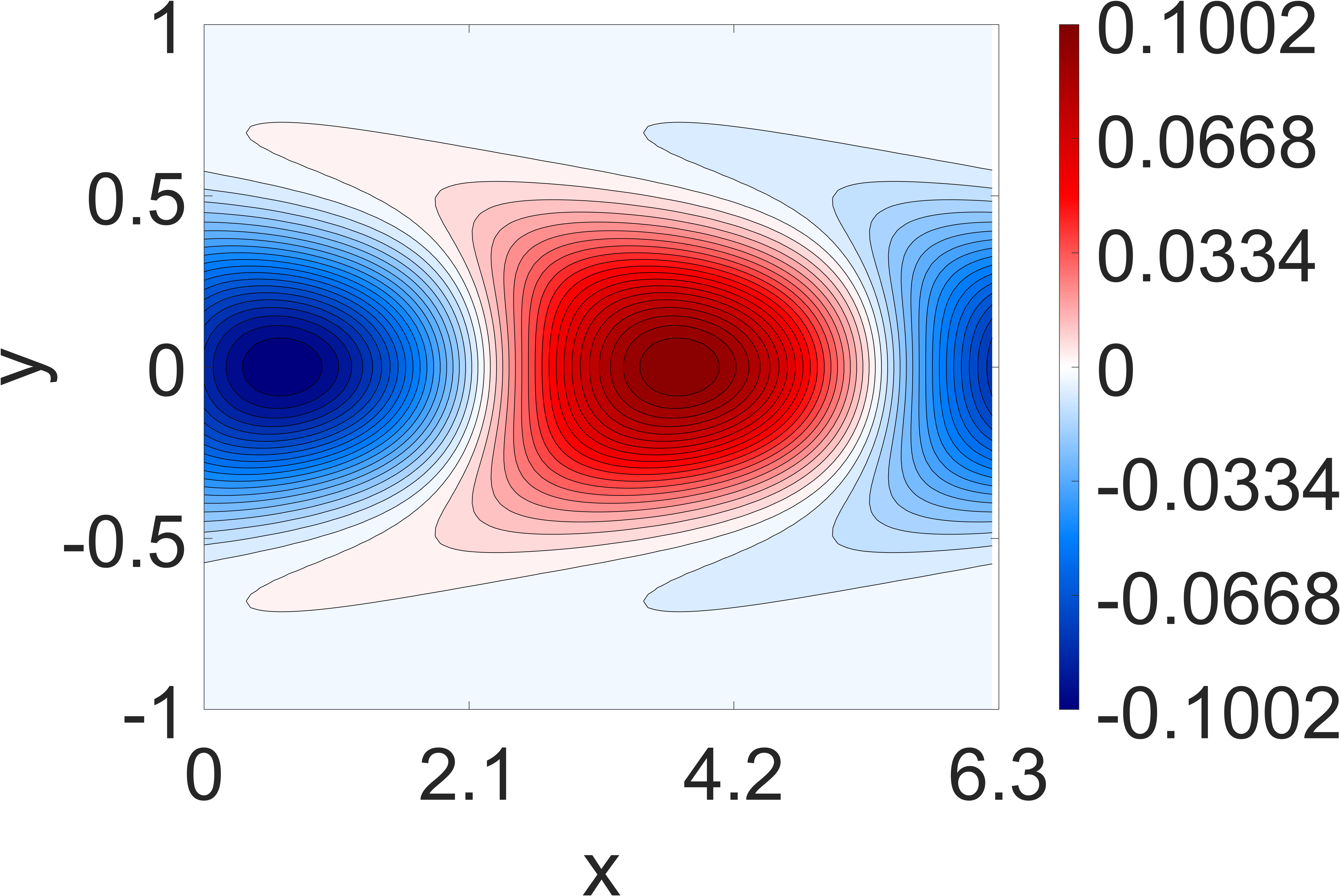}%
    }

    \caption{Streamwise (a,c) forcing modes $\widehat{f}_x$ and (b,d) response modes $\widehat{u}$ for channel flow between parallel flat plates at $Re = 358$, $k_z = 1$, and $\omega = 1$, computed on an $N_x \times N_y = 120\times120$ grid with (a,b) the matrix-free method and (c,d) the sparse-matrix method.
    }
    \label{fig:forcing_response_results}
\end{figure}

Table~\ref{tab:grid_convergence} reports the relative errors between the matrix-free and sparse-matrix methods on several grids. The errors are small on all grids: $\varepsilon_\sigma$ decreases to $\mathcal{O}(10^{-11})$ at $N_x=N_y=140$, while $\varepsilon_{\widehat{\mathbf{u}}}$ and $\varepsilon_{\widehat{\mathbf{f}}}$ remain at $\mathcal{O}(10^{-7})$ and $\mathcal{O}(10^{-6})$, respectively. These remaining differences are consistent with the solver tolerances in Section~\ref{sec:gmres_matrixfree} and with the continuous adjoint $\mathcal{H}^\dagger$ used in the matrix-free method, whose discretization approximates the conjugate transpose $\mathbf{H}^*$ required by \texttt{svds} only up to discretization error. The sparse-matrix method instead uses the conjugate transposes of the LU factors, i.e., the exact discrete adjoint. The streamwise forcing and response modes computed with the matrix-free method (figures~\ref{fig:forcing_response_results}(a,b)) agree well with those from the sparse-matrix method (figures~\ref{fig:forcing_response_results}(c,d)).

\begin{table}[!htbp]
\vspace{2ex}
\centering
\small
\setlength{\tabcolsep}{4pt}
\caption{Singular values $\sigma$ obtained from the sparse-matrix method and relative errors between matrix-free and sparse-matrix input-output analyses for channel flow between parallel flat plates at $Re = 358$, $k_z = 1$, and $\omega = 1$.}
\vspace{-2ex}
\label{tab:grid_convergence}
\begin{tabular}{@{}cc c ccc@{}}
\toprule
$N_x = N_y$ & $N=N_xN_y$ & $\sigma$ & $\varepsilon_{{\sigma}}$ & $\varepsilon_{\widehat{\mathbf{u}}}$ & $\varepsilon_{\widehat{\mathbf{f}}}$ \\
\midrule
36  & 1296  & 21.072  & $3.26\times10^{-8}$  & $2.67\times10^{-7}$  & $8.88\times10^{-6}$  \\
60  & 3600  & 21.072  & $2.52\times10^{-10}$ & $2.52\times10^{-7}$  & $2.14\times10^{-6}$  \\
100 & 10000 & 21.072  & $1.69\times10^{-10}$ & $5.71\times10^{-8}$  & $5.01\times10^{-7}$  \\
140 & 19600 & 21.072  & $3.49\times10^{-11}$ & $2.21\times10^{-7}$  & $9.86\times10^{-7}$  \\
\bottomrule
\end{tabular}
\end{table}

\vspace{0ex}
\subsection{Flow between streamwise wavy walls (wavy-wall channel flow)}
\label{sec:results_wavywall}
\vspace{0ex}

Full-matrix \cite{chavarin2020resolvent} and sparse-matrix \cite{george2026biglobal} approaches have been used to perform input-output analysis of flows over complex geometries. To assess the robustness of the matrix-free method for a base flow that varies in both $x$ and $y$, we apply it to flow between streamwise wavy walls with the 2D base flow $\boldsymbol{U}(x,y)=[U(x,y), V(x,y),0]^\text{T}$. Because the preconditioner is only an approximation for this configuration, this case also assesses the computational performance of the matrix-free method associated with the 2D base flow. Lengths are normalized by $h$, half the distance between the mean positions of the top and bottom walls, and velocities are normalized by the bulk velocity $U_b$, so that $Re=U_b h/\nu$. The symmetric wall geometry is $y=\pm [1 + A_w \sin(2\pi x/L_x)]$, with amplitude $A_w = 0.12$ and streamwise domain length $L_x = 2.4$. The wall-normal domain $y \in [-L_y, L_y]$ with $L_y = 1.132$ encloses the wavy walls.

The solid walls are represented by the volume penalty term $-\Gamma\boldsymbol{u}/\eta$ in equation~\eqref{eq:ns_decomposed_momentum}. The mask function $\Gamma$ approaches 1 in the solid domain and 0 in the fluid domain (figure~\ref{fig:poiseuille_vs_wavywall}(b)), and transitions smoothly across the interface over a thickness set by the optimal interface thickness $\delta_*$ \cite{hester2021improving}. Following \citet{hester2021improving}, we construct the mask as
\begin{equation}
\Gamma(d_{\perp}) = \hat{\Gamma}_{\mathrm{erf}}\!\left(\frac{d_{\perp}}{\delta_*}\right),
\qquad
\hat{\Gamma}_{\mathrm{erf}}(s) = \tfrac{1}{2}\left[1 - \operatorname{erf}(\sqrt{\pi}\,s)\right],
\label{eq:mask_Gamma}
\end{equation}
where $\operatorname{erf}(s) = \frac{2}{\sqrt{\pi}} \int_{0}^{s} e^{-t^{2}}\, \mathrm{d}t$ is the error function and $d_{\perp}$ is the signed distance from a grid point to the closest point on the interface $\partial\Omega$, with $d_{\perp}>0$ in the fluid, $d_{\perp}<0$ in the solid, and $d_{\perp}=0$ on the interface.

The interface thickness is expressed in terms of the non-dimensional length scale $\epsilon = \sqrt{\nu \tau}/h$, where $\tau$ is the dimensional damping time scale, while the non-dimensional damping time scale in equation~\eqref{eq:ns_decomposed_momentum} is $\eta = \tau U_b/h$. Thus, $\eta$ is the ratio of the damping to the inertial time scale, $\epsilon$ is the ratio of the viscous damping length scale to $h$, and the two are related by $\eta=Re\,\epsilon^2$. Following \citet{hester2021improving}, we consider the regime in which the damping length and time scales are balanced $\eta = \epsilon= \frac{1}{Re}$, and choose $\delta_* = 3.1134\, \epsilon$, which yields $\mathcal{O}(\epsilon^2)$ convergence. The resulting distribution of $\Gamma$ associated with the interface is shown in figure~\ref{fig:poiseuille_vs_wavywall}(b). The same mask function and penalty parameter are used in the input-output analysis. Note that the matrix-free method itself does not depend on how the base flow is obtained.

\begin{figure}[!htbp]
    \centering

    \begin{minipage}[t]{0.48\linewidth}
        \centering
        \includegraphics[width=\linewidth]{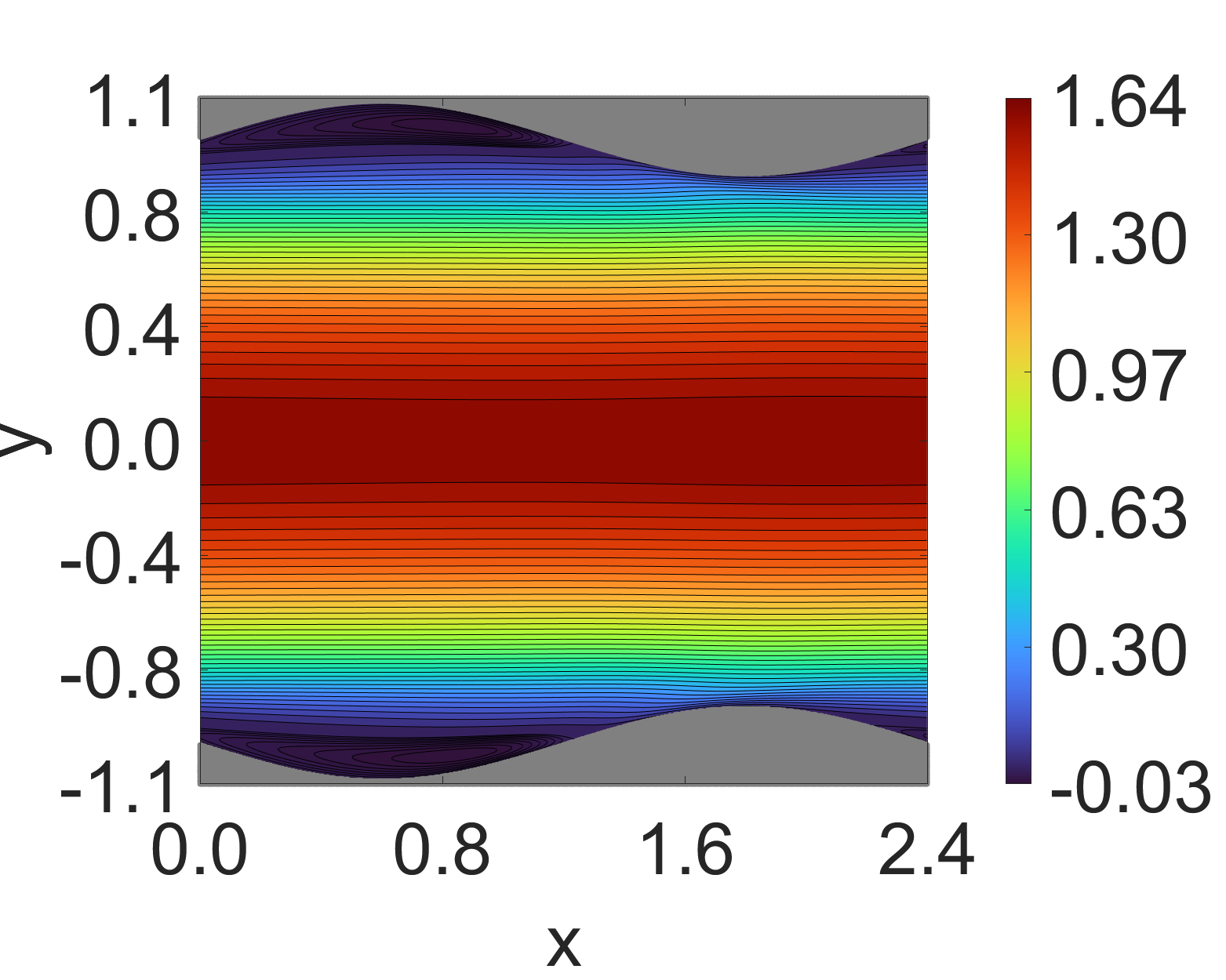}
        \small (a)
    \end{minipage}%
    \hfill
    \begin{minipage}[t]{0.48\linewidth}
        \centering
        \includegraphics[width=\linewidth]{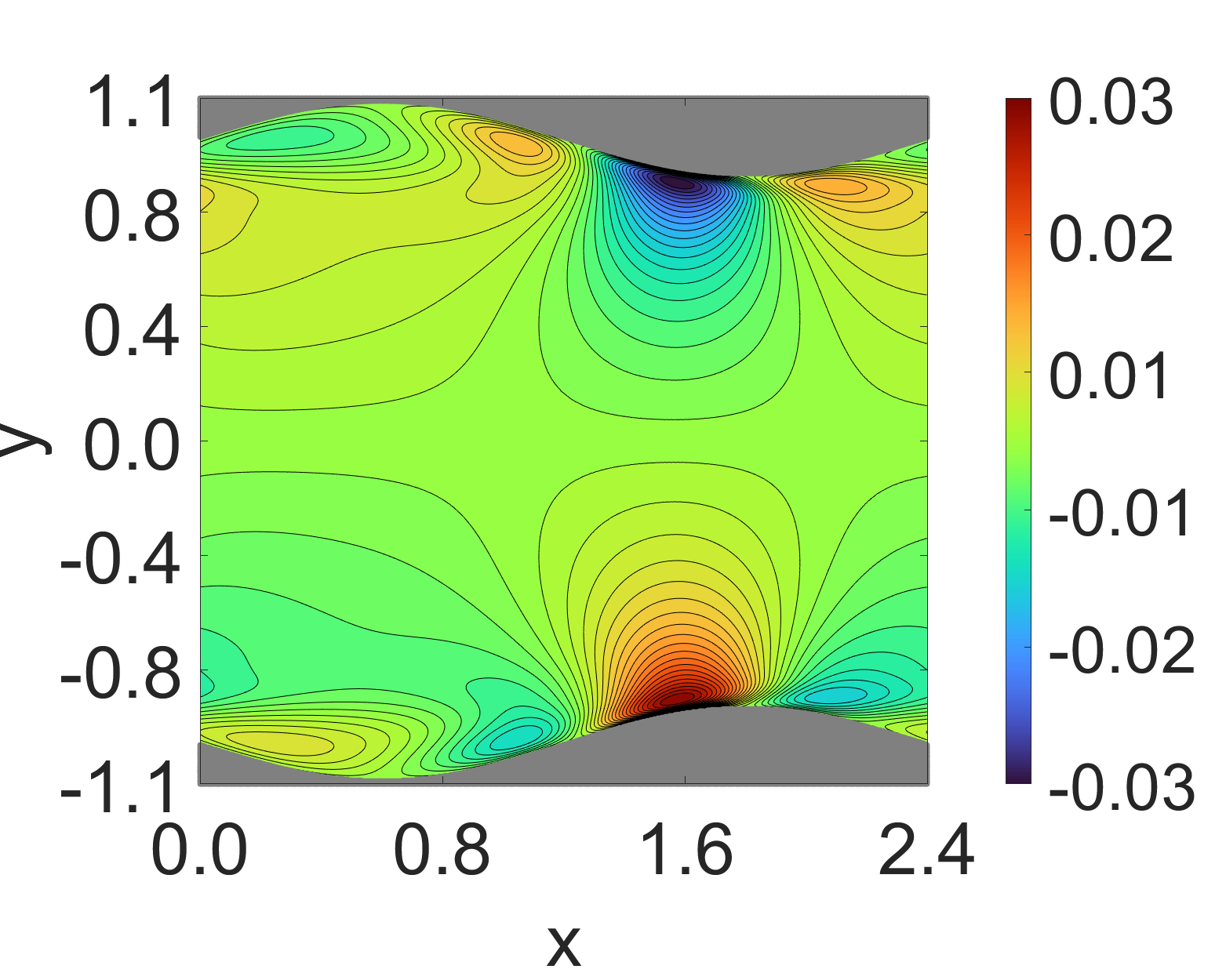}
        \small (b)
    \end{minipage}

    \caption {Steady base flow of wavy-wall channel flow at $Re = 1500$:
    (a) Streamwise component $U(x,y)$ and (b) wall-normal component $V(x,y)$. }
    \label{fig:meanflow_Re1500}
\end{figure}

The steady base flow is obtained from two-dimensional direct numerical simulations with this volume penalty method, implemented in the spectral solver Dedalus~\citep{burns2020dedalus}. At $Re = 500$, we use a grid size of $( N_x, N_y) = (608, 672)$, while at $Re = 1500$, the grid size is $( N_x, N_y) = (1024, 1536)$ in the $x$ and $y$ directions. The maximum time step is 0.005, with periodic boundary conditions applied at the streamwise boundaries. We run Dedalus simulations for long enough time until the flow converges to the steady-state solution. We then average the velocity field in time over the final steady-state phase. For example, the 2D steady base flow $U(x,y)$ and $V(x,y)$ at $Re=1500$ is shown in figure~\ref{fig:meanflow_Re1500}. The obtained 2D base flow is then interpolated to the grid of input-output analysis through a linear interpolation, and we use the same volume penalty method to perform input-output analysis of flow between streamwise wavy walls.

Table~\ref{tab:grid_convergence2} shows the leading singular value and the relative errors between the sparse-matrix and matrix-free methods for the wavy-wall channel flow. We observe grid convergence and close agreement between the two methods. The leading singular value converges to $\sigma\approx 5.15$ at $N_x=N_y=140$, and the matrix-free method on the $600\times600$ grid also gives $\sigma=5.15$. The relative errors of the response and forcing modes decrease to $\mathcal{O}(10^{-5})$ and $\mathcal{O}(10^{-4})$, respectively, at $N_x\times N_y=140\times140$, and $\varepsilon_\sigma$ decreases from $\mathcal{O}(10^{-3})$ at $N_x=N_y=30$ to $\mathcal{O}(10^{-5})$ at $N_x=N_y=140$. The particularly small $\varepsilon_\sigma$ at $N_x=N_y=100$ is coincidental: the result of \texttt{svds} depends on its starting vector, and repeating the matrix-free calculation at $N_x=N_y=100$ with five different random starting vectors gives $\varepsilon_\sigma$ between $1.3\times10^{-6}$ and $1.5\times10^{-5}$. 

The relative errors for flow between streamwise wavy walls (Table~\ref{tab:grid_convergence2}) are larger than those for channel flow between parallel flat plates (Table~\ref{tab:grid_convergence}). These errors are not limited by the GMRES tolerance: tightening it from $10^{-7}$ to $10^{-10}$ leaves the errors in Table~\ref{tab:grid_convergence2} essentially unchanged. Instead, $\varepsilon_{\widehat{\mathbf{u}}}$ and $\varepsilon_{\widehat{\mathbf{f}}}$ decrease with grid refinement, which indicates a discretization-level difference between the two methods. We attribute it mainly to the continuous adjoint used in the matrix-free method, whose discretization approximates $\mathbf{H}^*$ only up to discretization error (Section~\ref{sec:gmres_matrixfree}). This error is larger for flow between wavy walls because of the steep gradients of the mask function $\Gamma$ and of the base flow near the solid-fluid interface.

\begin{table}[!htbp]
\centering
\small
\setlength{\tabcolsep}{4pt}
\caption{Singular values $\sigma$ obtained from the sparse-matrix method and relative errors between matrix-free and sparse-matrix input-output analyses for flow between wavy walls with $Re=500$, $k_z=1$, and $\omega=1$ across various grids.}
\label{tab:grid_convergence2}
\begin{tabular}{@{}cccccc@{}}
\toprule
$N_x = N_y$ & $N=N_xN_y$ & $\sigma$ & $\varepsilon_{\sigma}$ & $\varepsilon_{\widehat{\mathbf{u}}}$ & $\varepsilon_{\widehat{\mathbf{f}}}$ \\
\midrule
30  & 900  & $5.03$ & $4.66\times10^{-3}$ & $3.40\times10^{-2}$ & $5.91\times10^{-2}$ \\
60  & 3600  & $5.34$ & $1.50\times10^{-4}$ & $5.51\times10^{-4}$ & $4.76\times10^{-3}$ \\
100 & 10000 & $5.18$ & $4.12\times10^{-7}$ & $8.63\times10^{-5}$ & $1.25\times10^{-3}$ \\
140 & 19600 & $5.15$ & $1.22\times10^{-5}$ & $3.04\times10^{-5}$ & $5.68\times10^{-4}$ \\
\bottomrule
\end{tabular}
\end{table}

\begin{figure}[!htbp]
    \centering

    \subfloat[]{%
        \includegraphics[width=0.48\linewidth]{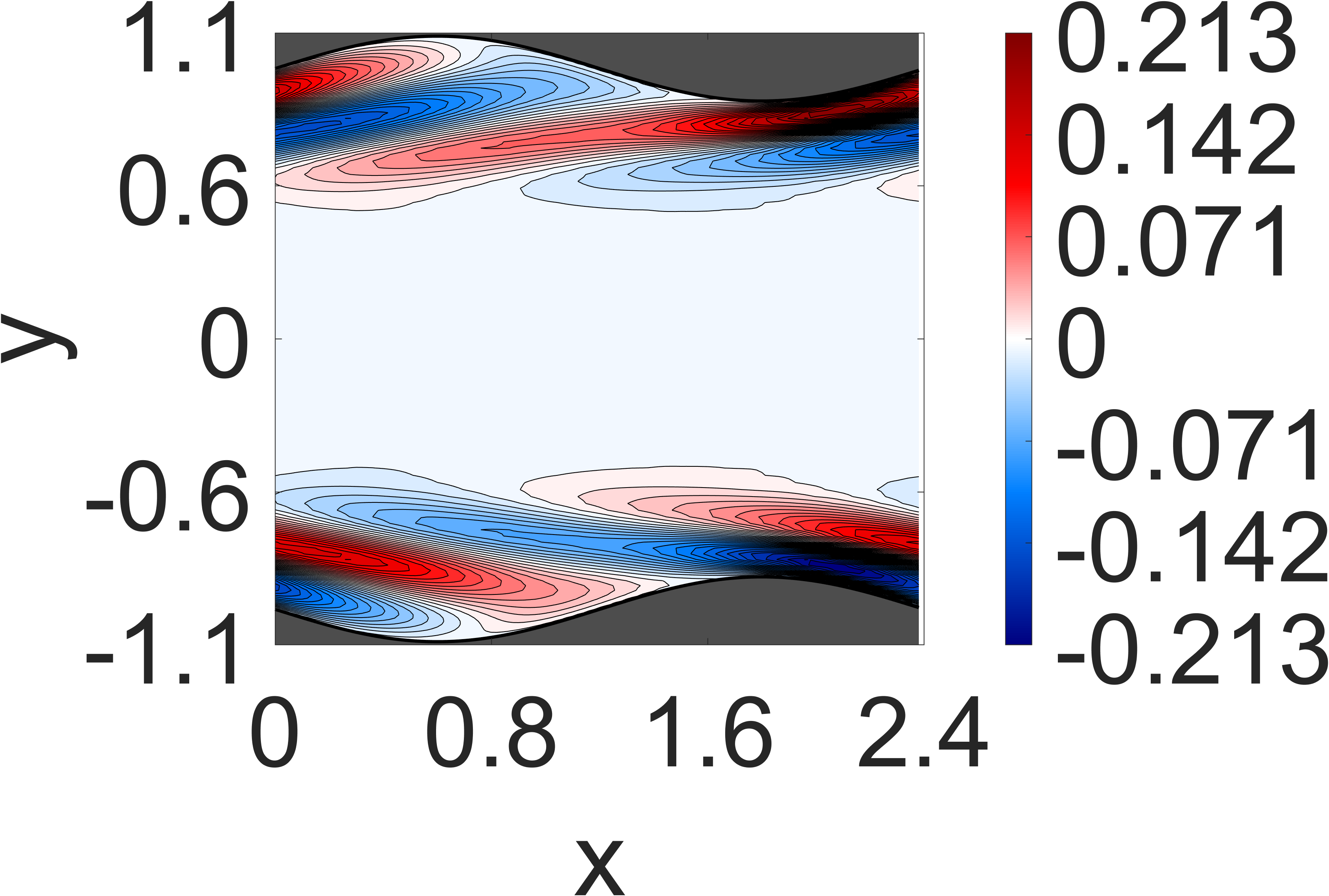}%
    }
    \hfill
    \subfloat[]{%
        \includegraphics[width=0.48\linewidth]{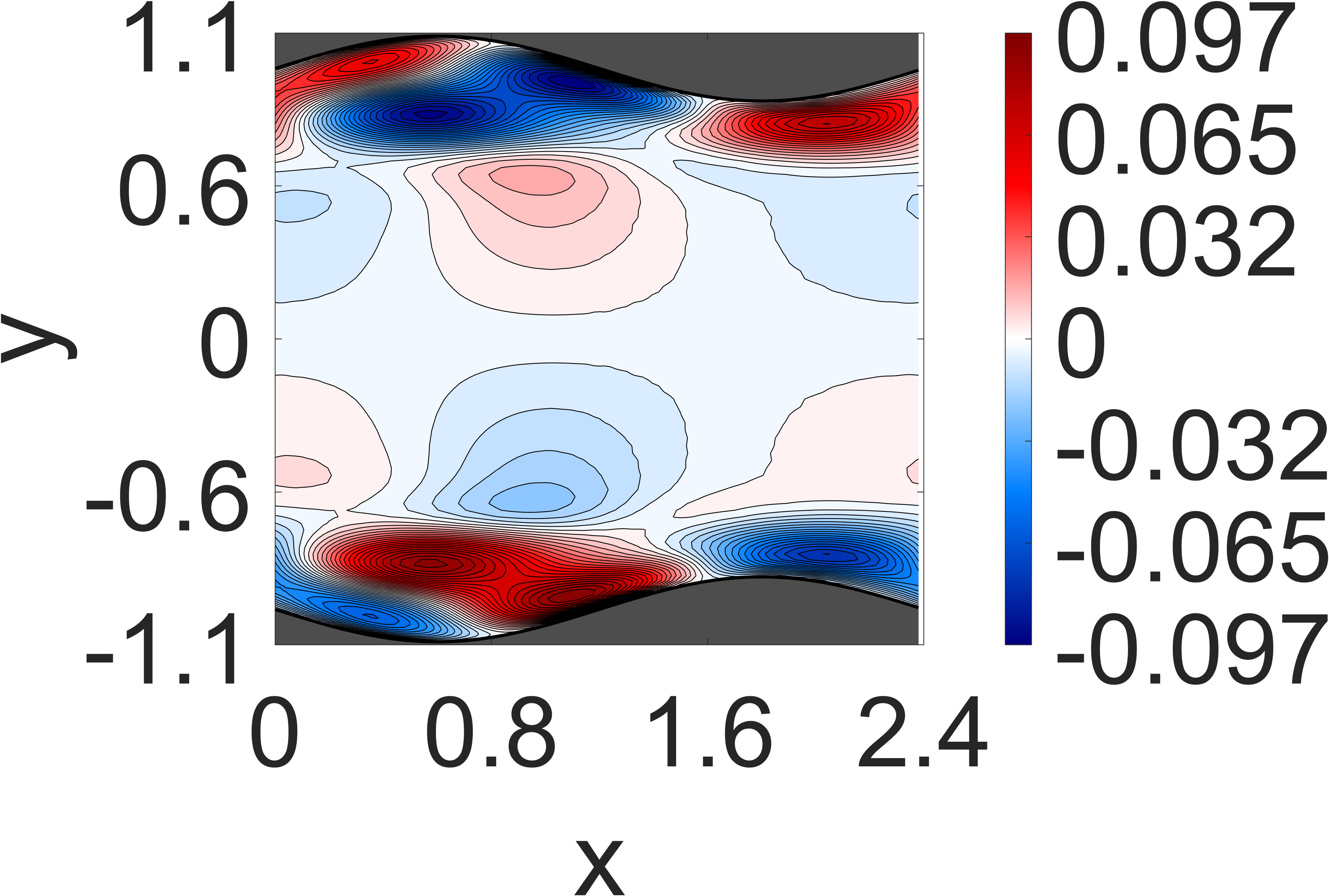}%
    }
    \vspace{-2ex}
    \subfloat[]{%
        \includegraphics[width=0.48\linewidth]{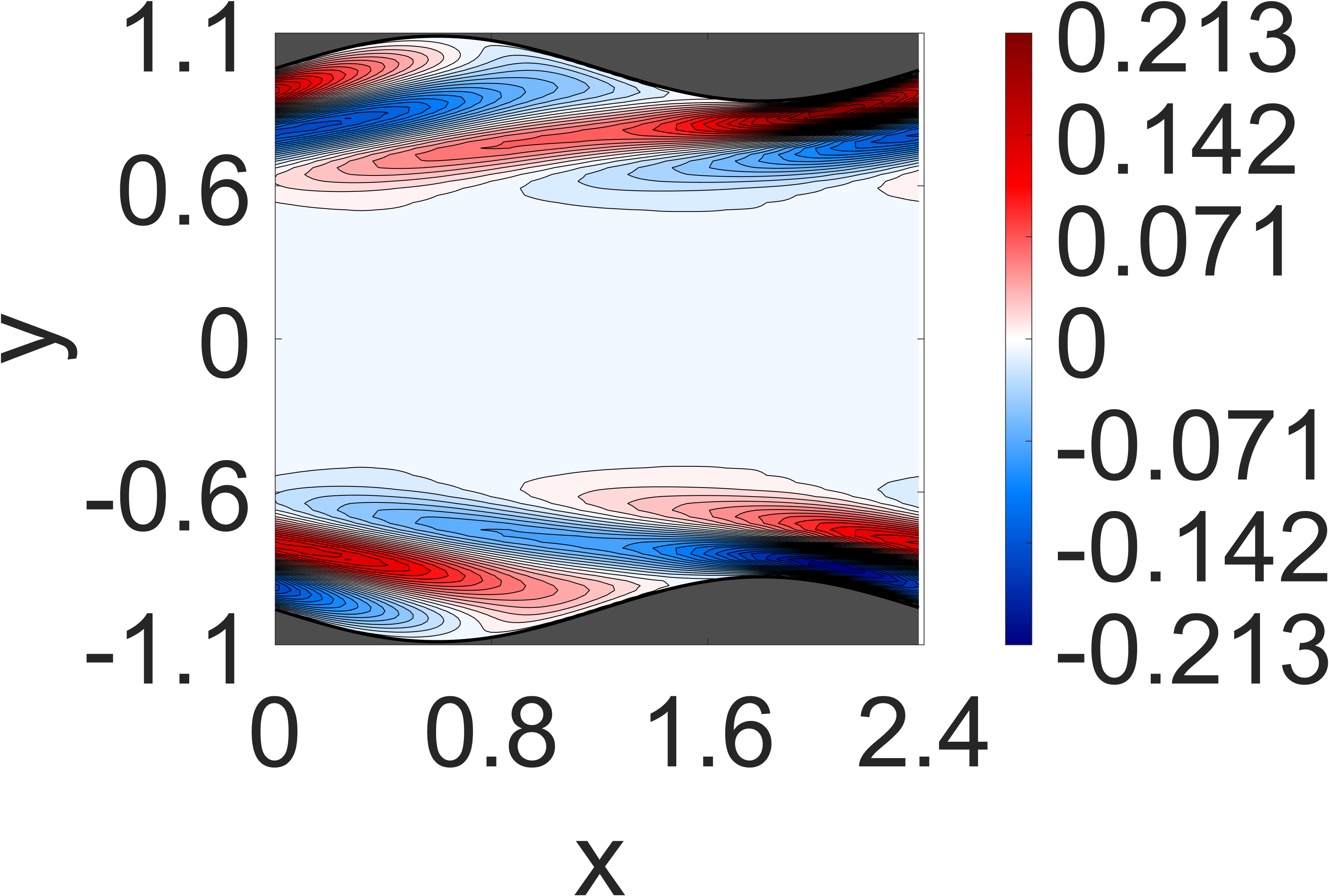}%
    }
    \hfill
    \subfloat[]{%
        \includegraphics[width=0.48\linewidth]{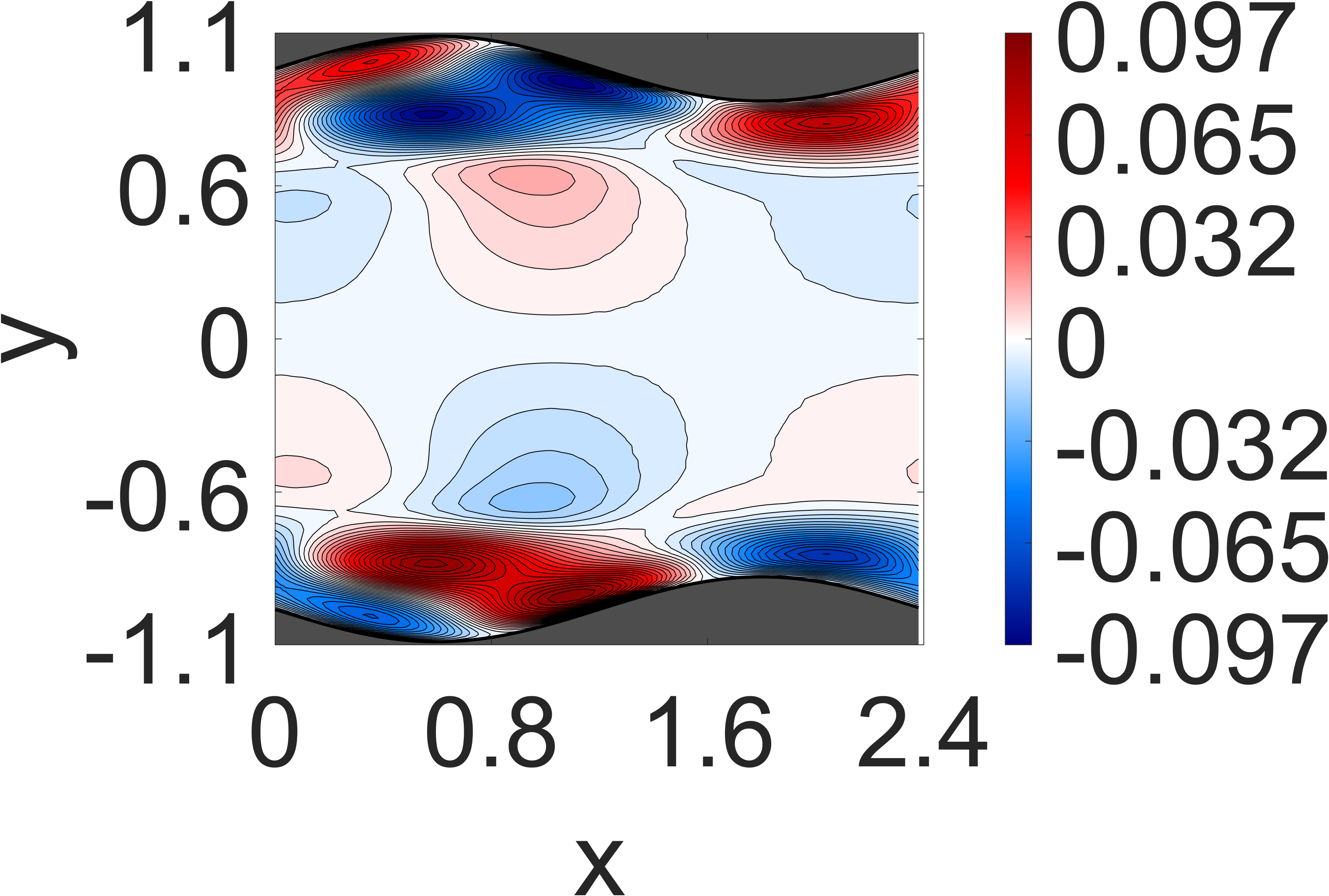}%
    }
    \caption{Panels (a) and (b) are obtained from matrix-free input-output analysis at grid size $N_x \times N_y=120\times120$, showing (a) streamwise forcing mode ($\widehat{f}_x$) and (b) streamwise response mode ($\widehat{u}$). Panels (c) and (d) are obtained from sparse-matrix input-output analysis at grid size $N_x \times N_y=120\times120$, showing (c) the streamwise forcing mode ($\widehat{f}_x$) and (d) the streamwise response mode ($\widehat{u}$).  All panels are associated with flow between symmetric wavy walls at $Re = 500$, $k_z = 1$, and $\omega = 1$.
    }
    \label{fig:forcing_response_results_wavywall}
\end{figure}

Figure~\ref{fig:forcing_response_results_wavywall} depicts the streamwise forcing and response modes at $Re = 500$, spanwise wavenumber $k_z = 1$, and temporal frequency $\omega = 1$ for flow between streamwise wavy walls on the grid $N_x \times N_y = 120 \times 120$. Panels (a) and (b) in figure~\ref{fig:forcing_response_results_wavywall} show results from the matrix-free input-output analysis, which agree well with those obtained from the sparse-matrix method shown in figure~\ref{fig:forcing_response_results_wavywall}(c,d).

\begin{figure}[!htbp]
    \centering
    \subfloat[]{%
    \includegraphics[width=0.48\linewidth]{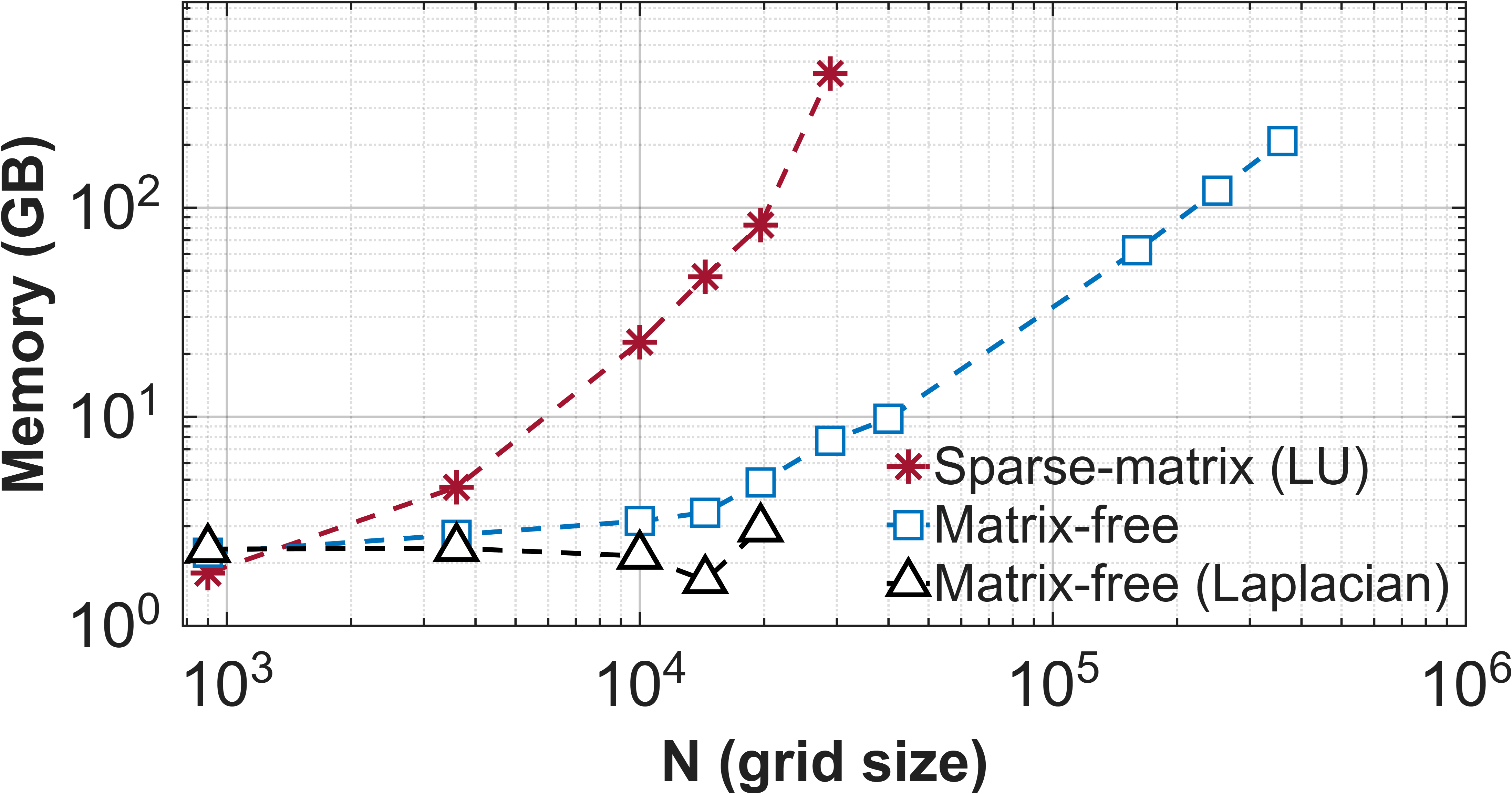}
    }
    \hfill
     \subfloat[]{   \includegraphics[width=0.48\linewidth]{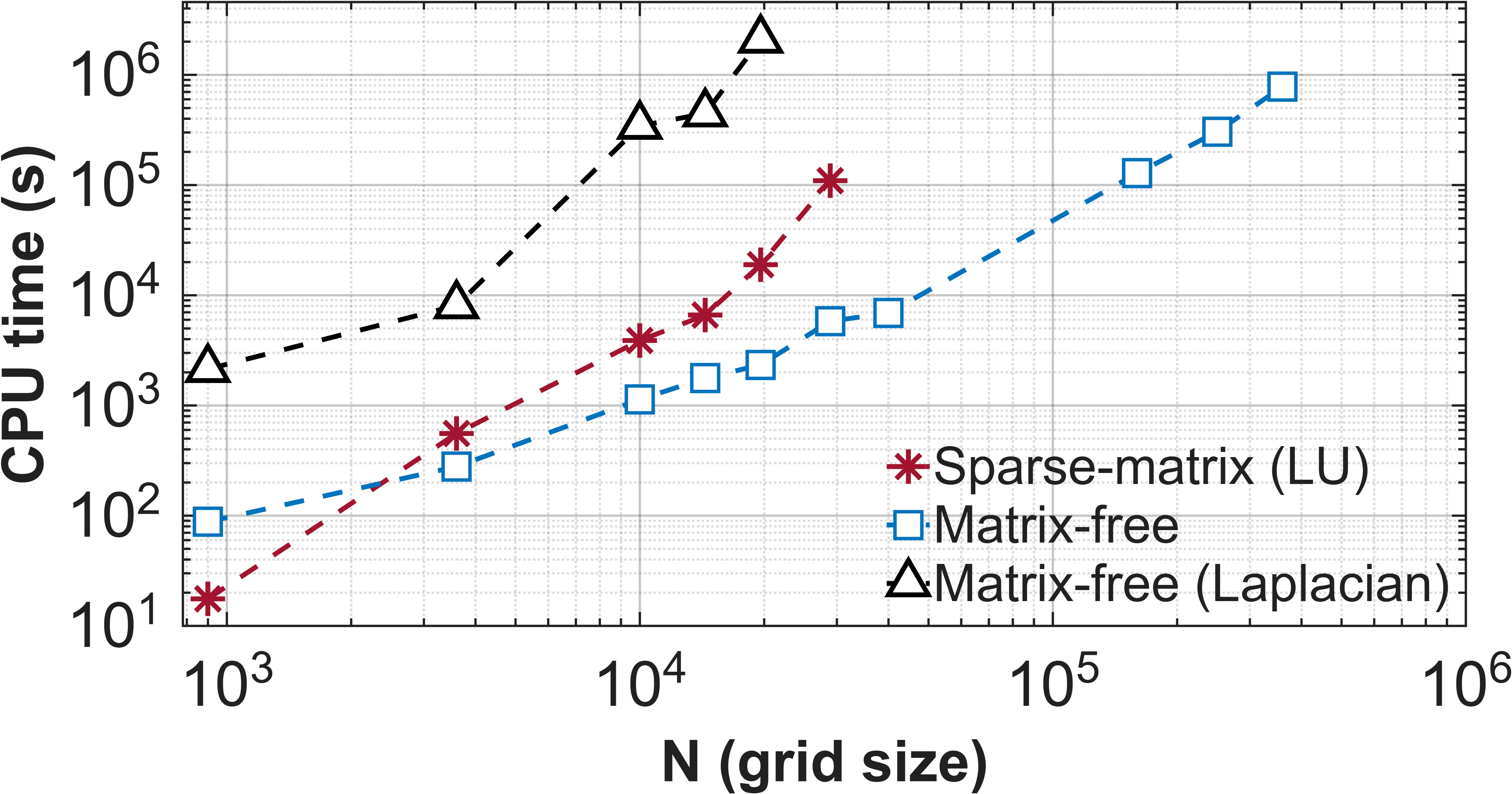} }
    \caption{(a) Memory usage and (b) CPU times for flow between wavy walls with 2D base flow $\boldsymbol{U}(x,y)=[U(x,y),V(x,y),0]^\text{T}$ using matrix-free method with physics-informed resolvent-based preconditioner (``Matrix-free" in the legend), matrix-free method with Laplacian-based preconditioner (``Matrix-free (Laplacian)" in the legend), and the sparse-matrix method with LU factorization (``Sparse-matrix (LU)" in the legend) across grid sizes $N=N_xN_y$ with $N_x \times N_y \in[30\times30,60\times60,100\times100,120\times 120, 140\times140,170\times170,200\times200,400\times400,500\times500,600\times600$].  The cases with $200\times 200$, $400\times400$, $500\times500$, and $600\times 600$ grids only use the matrix-free method with the resolvent-based preconditioner because the sparse-matrix method on these grids will run out of $500$~GB
    of memory, and the matrix-free method with a Laplacian-based preconditioner cannot be completed within a reasonable time. The Laplacian-based preconditioner is tested only up to the $140\times140$ grid. This wavy-wall channel flow benchmark is associated with $Re=500$, $k_z=1$, and $\omega=1$.
}
    \label{fig:cpu_memory_usage_wavywalls}
\end{figure}

Figure~\ref{fig:cpu_memory_usage_wavywalls} compares the memory usage and CPU time for wavy-wall channel flow using the sparse-matrix method, the matrix-free method with the physics-informed resolvent-based preconditioner described in Section~\ref{sec:resolvent_preconditioner}, and the matrix-free method with a 1D Laplacian-based preconditioner in equation~\eqref{eq:laplacian_preconditioner}. For brevity, `matrix-free method' hereafter refers to the method with the resolvent-based preconditioner unless stated otherwise. All benchmarks were run on the Storrs High-Performance Computing cluster at the University of Connecticut, with 503~GB of memory and 126 cores per node available for users. For all benchmarks, we request at most 500~GB per job, leaving part of the node memory in reserve. Memory consumption was measured with the Slurm command \texttt{seff}, and CPU time with the MATLAB function \texttt{cputime}. All benchmarks use a single computational thread, so the reported CPU time equals the wall-clock time, although using multi-threading can accelerate both sparse-matrix and matrix-free input-output analysis frameworks.

Figure~\ref{fig:cpu_memory_usage_wavywalls}(a) shows that the sparse-matrix method requires significantly more memory than the matrix-free method for flow between streamwise wavy walls. For example, at $N_x=N_y=170$, the sparse-matrix method requires about 57 times as much memory as the matrix-free method. At this grid, the memory of the sparse-matrix method increases faster than the trend on the coarser grids, which scales approximately as $N^{1.9}$ from $100\times100$ to $140\times140$. This is because the reported value is the peak memory, which includes temporary workspace of MATLAB's sparse LU solver. Completely full LU factors would require about 199~GB at the $N_x=N_y= 170$ grid, and the additional memory is likely due to the solver enlarging its workspace during the factorization, when the old and new workspaces are allocated at the same time. Because the peak memory determines whether a computation fits on a node, we use it for the comparison. Even on the $N_x=N_y=140$ grid, the sparse-matrix method still requires about 17 times as much memory as the matrix-free method. The total memory usage of the matrix-free method with the resolvent-based preconditioner is approximately 7.68~GB on the $170\times170$ grid and 208.1~GB on the $600\times600$ grid.

Figure~\ref{fig:cpu_memory_usage_wavywalls}(b) shows that the matrix-free method with the physics-informed resolvent-based preconditioner is significantly faster than the sparse-matrix method on large grids. Because the preconditioner only approximates $\mathbf{L}$ and $\mathbf{L}^\dagger$ for flow between streamwise wavy walls, each GMRES solve requires on average about 356 inner iterations at $N_x=N_y=140$ and about 343 at $N_x=N_y=600$, within two outer iterations; the number of GMRES iterations is thus nearly independent of the grid resolution. The matrix-free method is about 19 times faster than the sparse-matrix method at $N_x=N_y=170$ and about 8.1 times faster at $N_x=N_y=140$. The results indicate that on large grids, the cost of the LU factorization, whose nearly full factors make it scale like a dense factorization, far outweighs the cost of the preconditioned GMRES iterations. Although \texttt{svds} in the sparse-matrix method uses a tighter tolerance and a larger subspace dimension (Section~\ref{sec:gmres_matrixfree}), the CPU time of the sparse-matrix method on large grids is dominated by the LU factorization; for example, \texttt{svds} accounts for only about 3\% of its total CPU time at $N_x=N_y=170$. The CPU time difference between the two methods therefore results mainly from how the linear systems $\mathbf{L}\boldsymbol{\Psi}=\mathbf{B}\widehat{\mathbf{f}}$ and $\mathbf{L}^{\dagger}\boldsymbol{\Psi}^\dagger=\mathbf{C}^\dagger\widehat{\mathbf{f}}^\dagger$ are solved. The matrix-free method enables input-output analysis up to $N_x=N_y=600$, corresponding to a state-space dimension of $4N_xN_y=1.44\times 10^6$ complex variables, an order of magnitude larger than that allowed by the sparse-matrix method with the same computational resources (figure~\ref{fig:cpu_memory_usage_wavywalls}).

We also tested the matrix-free method with the Laplacian-based preconditioner in equation~\eqref{eq:laplacian_preconditioner} in place of the resolvent-based preconditioner. While the Laplacian-based preconditioner requires less memory than our physics-informed resolvent-based preconditioner (figure~\ref{fig:cpu_memory_usage_wavywalls}(a)), the matrix-free method with the Laplacian-based preconditioner exhibits a substantially steeper increase in CPU time (figure~\ref{fig:cpu_memory_usage_wavywalls}(b)) because it requires far more GMRES iterations in total, even though each application of the Laplacian-based preconditioner is cheaper. Its memory usage remains below 3~GB on all grids tested and is dominated by the baseline memory of MATLAB: the Laplacian-based preconditioner requires only $N_xN_y^2$ real entries, and restarted GMRES stores at most 251 Krylov vectors, so its memory does not grow with the total number of iterations. On all grids tested, computing the leading singular value with the Laplacian-based preconditioner requires even more CPU time than the sparse-matrix method, and its CPU time relative to that of the resolvent-based preconditioner grows as the grid is refined. At $N_x=N_y=140$, each GMRES solve requires on average $5.25\times 10^5$ inner iterations with the Laplacian-based preconditioner, compared with about 356 inner iterations with the resolvent-based preconditioner, i.e., more than $10^3$ times as many. This comparison demonstrates that incorporating the physics of the linearized dynamics into the preconditioner is essential for the convergence rate of GMRES and thus for the scalability of the matrix-free framework.

\begin{figure}[!htbp]
    \centering

    \subfloat[]{%
        \includegraphics[width=0.48\linewidth]{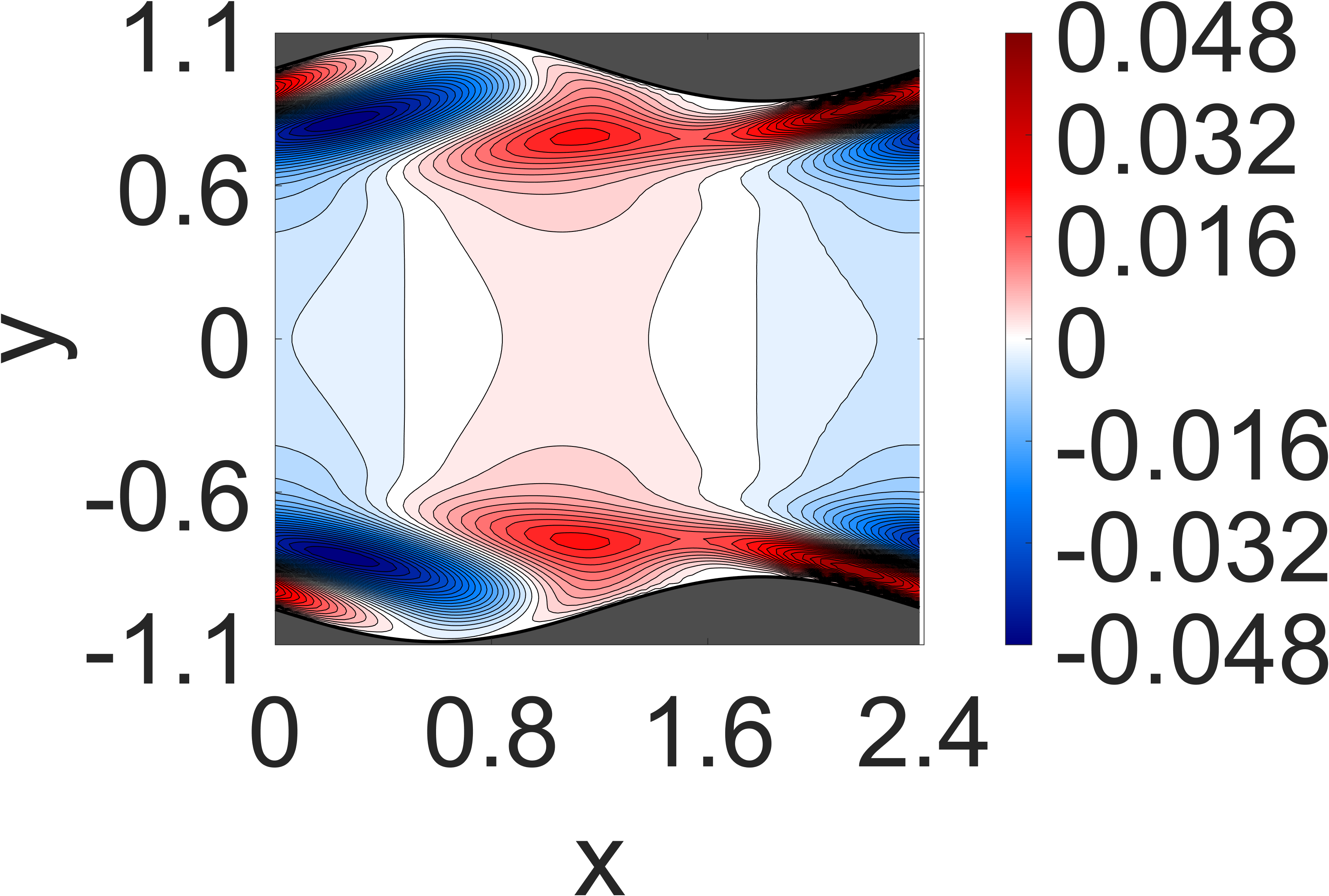}%
    }
    \hfill
    \subfloat[]{%
        \includegraphics[width=0.48\linewidth]{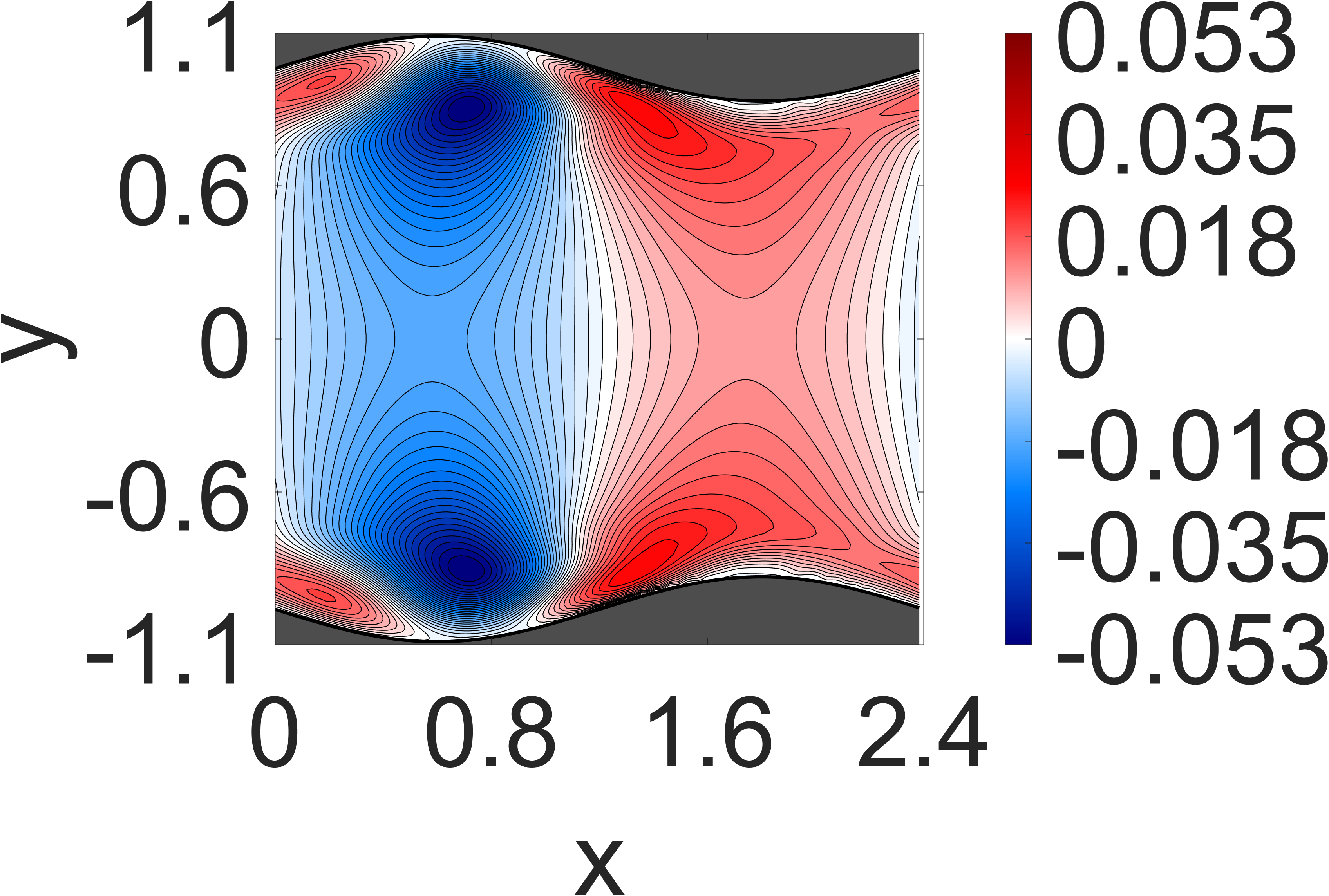}%
    }
    \vspace{-2ex}
    \subfloat[]{%
        \includegraphics[width=0.48\linewidth]{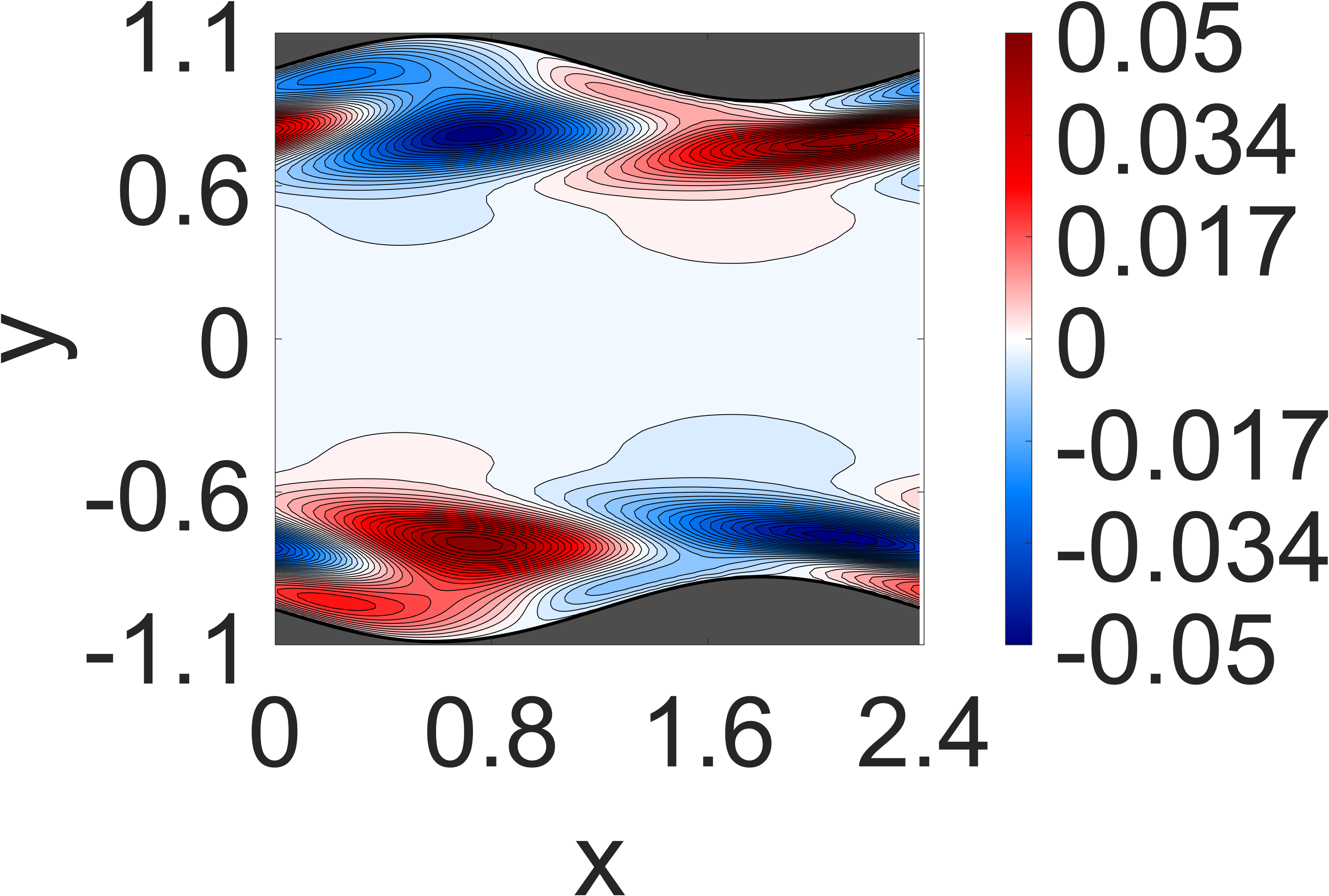}%
    }
    \hfill
    \subfloat[]{%
        \includegraphics[width=0.48\linewidth]{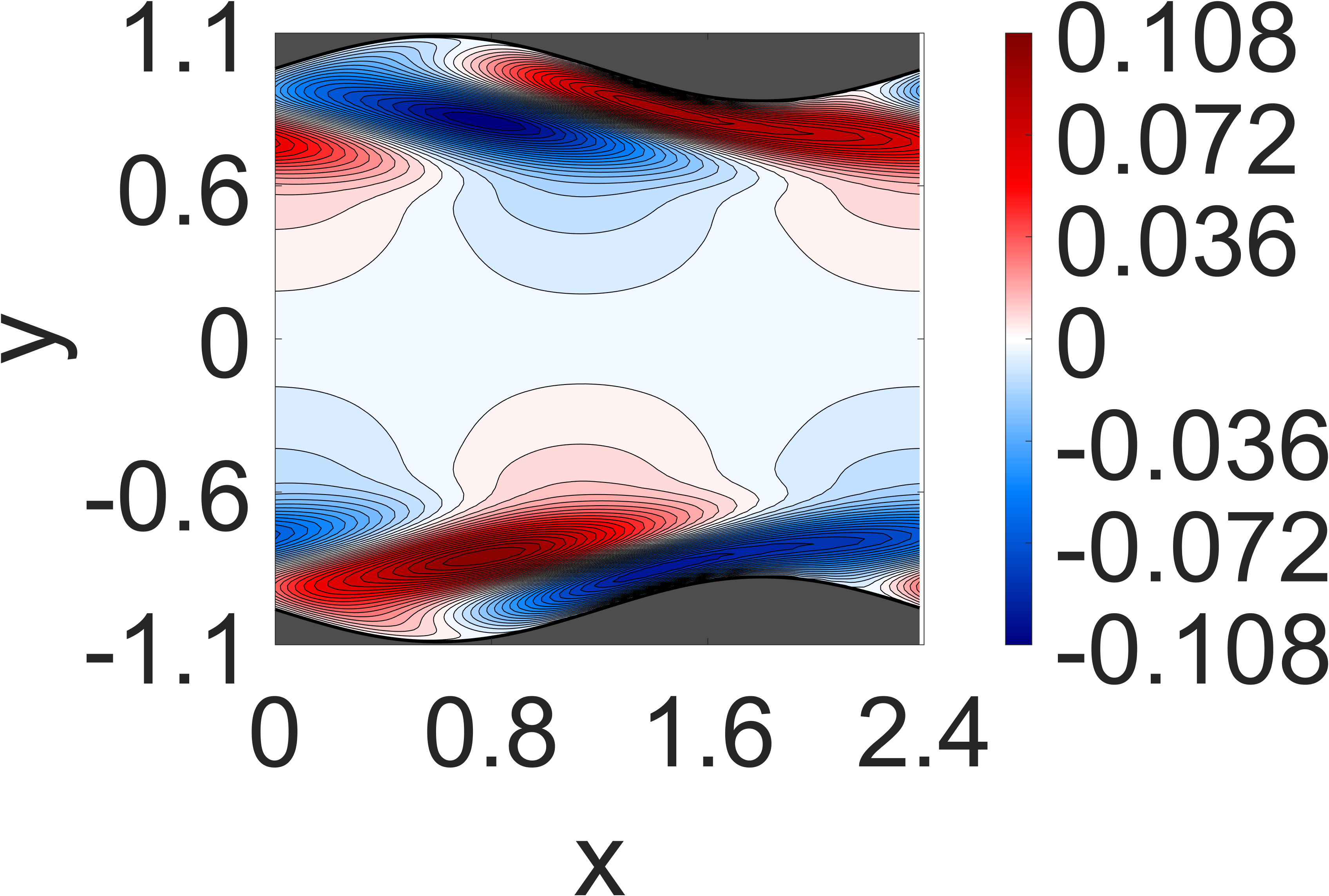}%
    }
    \caption{Matrix-free input-output analysis results at grid size $N_x \times N_y=140\times140$, showing (a) wall-normal forcing mode ($\widehat{f}_y$), (b) wall-normal response mode ($\widehat{v}$), (c) spanwise forcing mode ($\widehat{f}_z$), and (d) spanwise response mode ($\widehat{w}$).  All panels are associated with flow between symmetric streamwise wavy walls at $Re = 500$, $k_z = 1$, and $\omega = 1$.
    }
    \label{fig:yzforcing_response_results_wavywall}
\end{figure}

Now we discuss the flow physics of the forcing disturbances and amplified response (figure~\ref{fig:forcing_response_results_wavywall}) at $Re = 500$, $\omega = 1$, and $k_z = 1$. We find the strongest forcing structures in the streamwise direction to be shear-driven, stretched, and located close to the boundary of the wall, as observed in figure~\ref{fig:forcing_response_results_wavywall}(a). Comparing our results with input-output analysis of flow over a periodic hill \citep{george2026biglobal}, we find that here the forcing mode is able to follow the curvature of the wavy wall, while for the periodic hill, the strongest forcing follows the shear layer being generated at the top of the hill downstream. The peak of the streamwise response mode representing the most amplified velocities is also close to the wall (figure~\ref{fig:forcing_response_results_wavywall}(b)) with alternating bands of negative and positive flow structures along the wall. The response mode also distributes throughout the domain, while the forcing mode is more constrained to the near-wall regions. We further qualitatively compare the streamwise response modes in figure~\ref{fig:forcing_response_results_wavywall}(b) with the proper orthogonal decomposition modes of experimentally measured streamwise velocity fluctuations \citep{hamed2016transition}. We observe similarities in the spatial organization of the dominant structures close to the wavy wall interface, displaying alternating positive and negative velocity regions. We also present the wall-normal and spanwise input-output modes at $Re = 500$, $\omega = 1$, and $k_z = 1$ in figure~\ref{fig:yzforcing_response_results_wavywall}. Both wall-normal and spanwise forcing modes are observed to be strongest near the wall, while the wall-normal response mode is distributed throughout the domain. In figure~\ref{fig:yzforcing_response_results_wavywall}(d), we observe the spanwise response mode being more confined to the near-wall region compared with the wall-normal response mode.

\begin{figure}[!htbp]
    \centering

    \subfloat[]{%
        \includegraphics[width=0.48\linewidth]{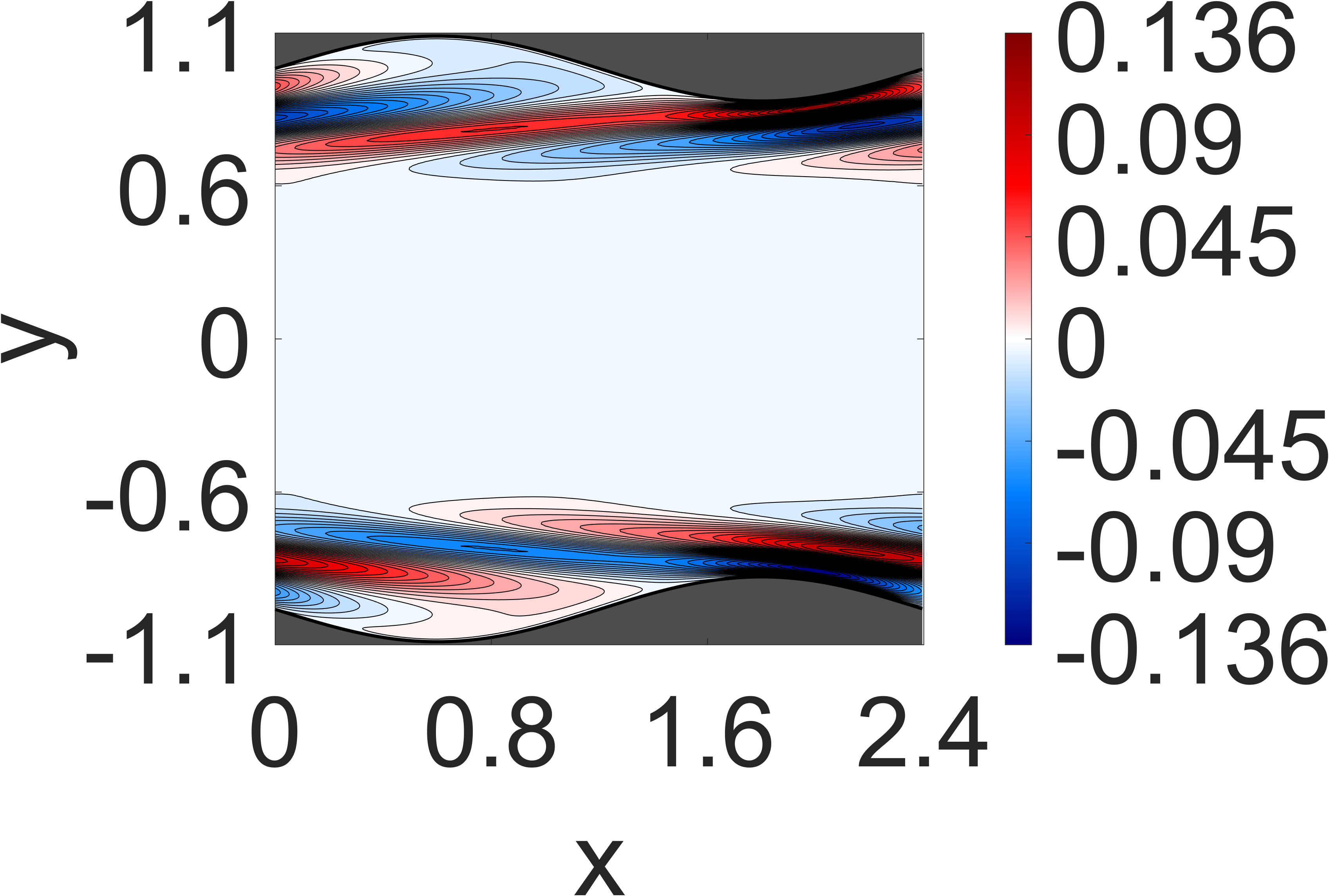}%
    }
    \hfill
    \subfloat[]{%
        \includegraphics[width=0.48\linewidth]{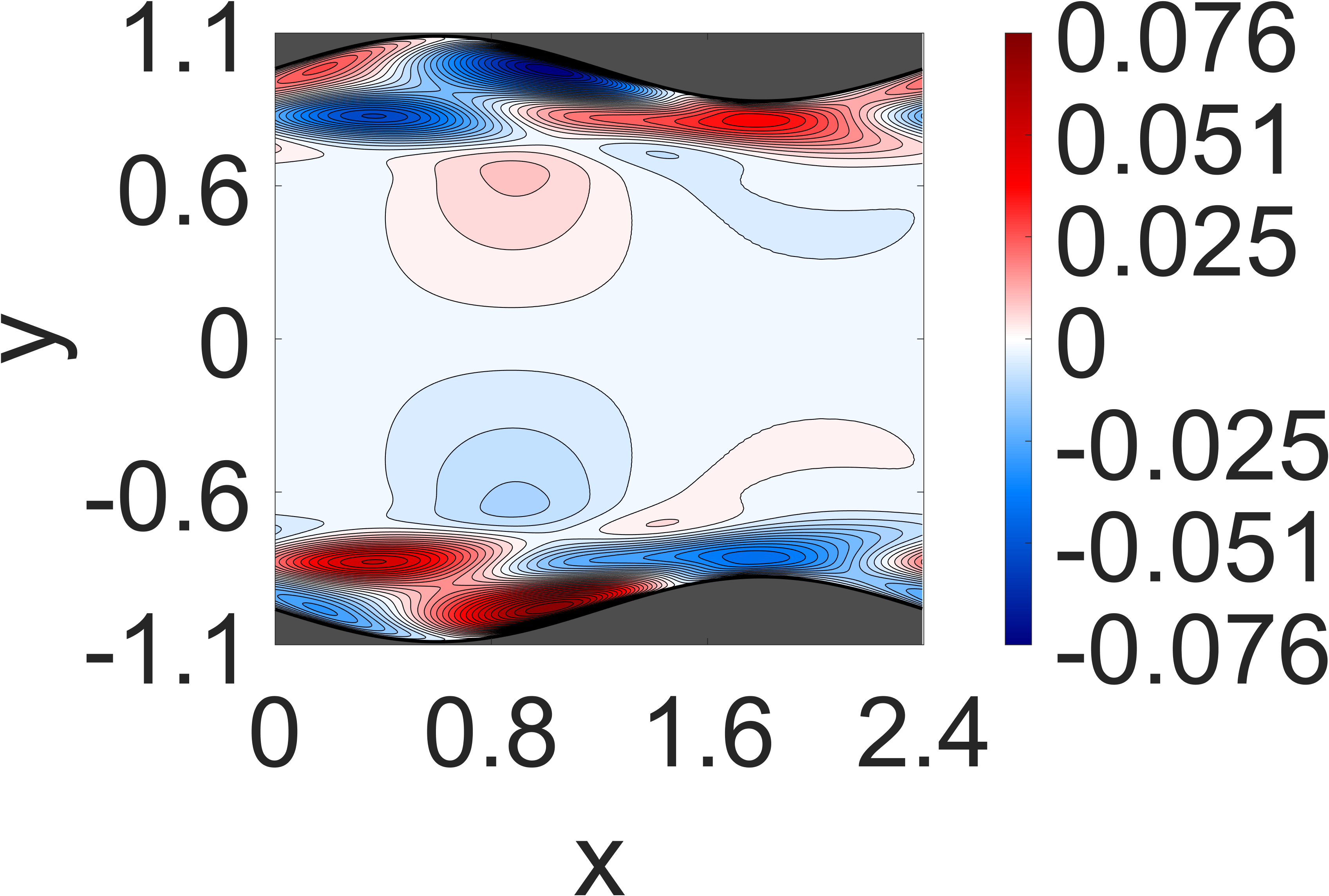}%
    }
    \vspace{-2ex}
    \subfloat[]{%
        \includegraphics[width=0.48\linewidth]{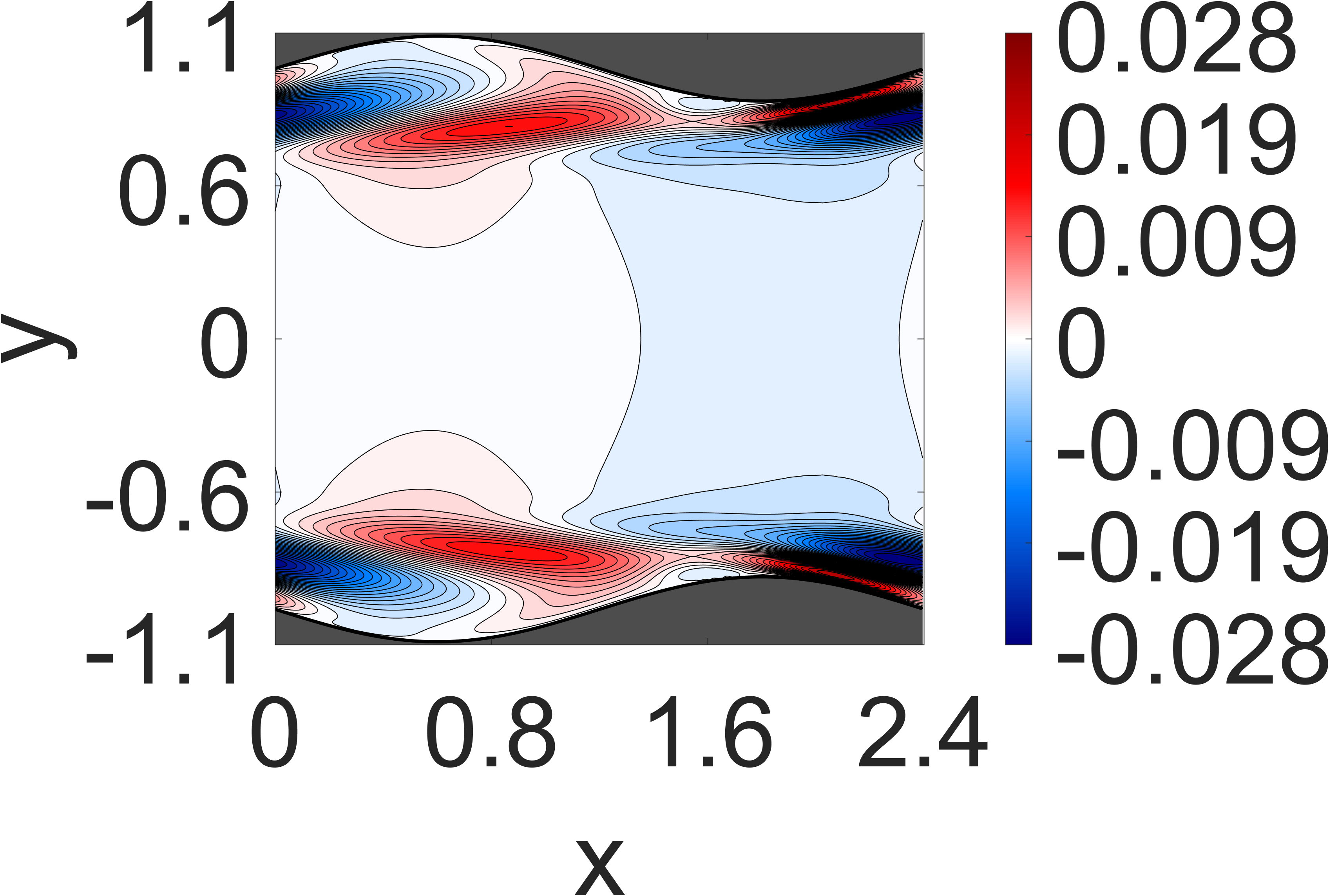}%
    }
    \hfill
    \subfloat[]{%
        \includegraphics[width=0.48\linewidth]{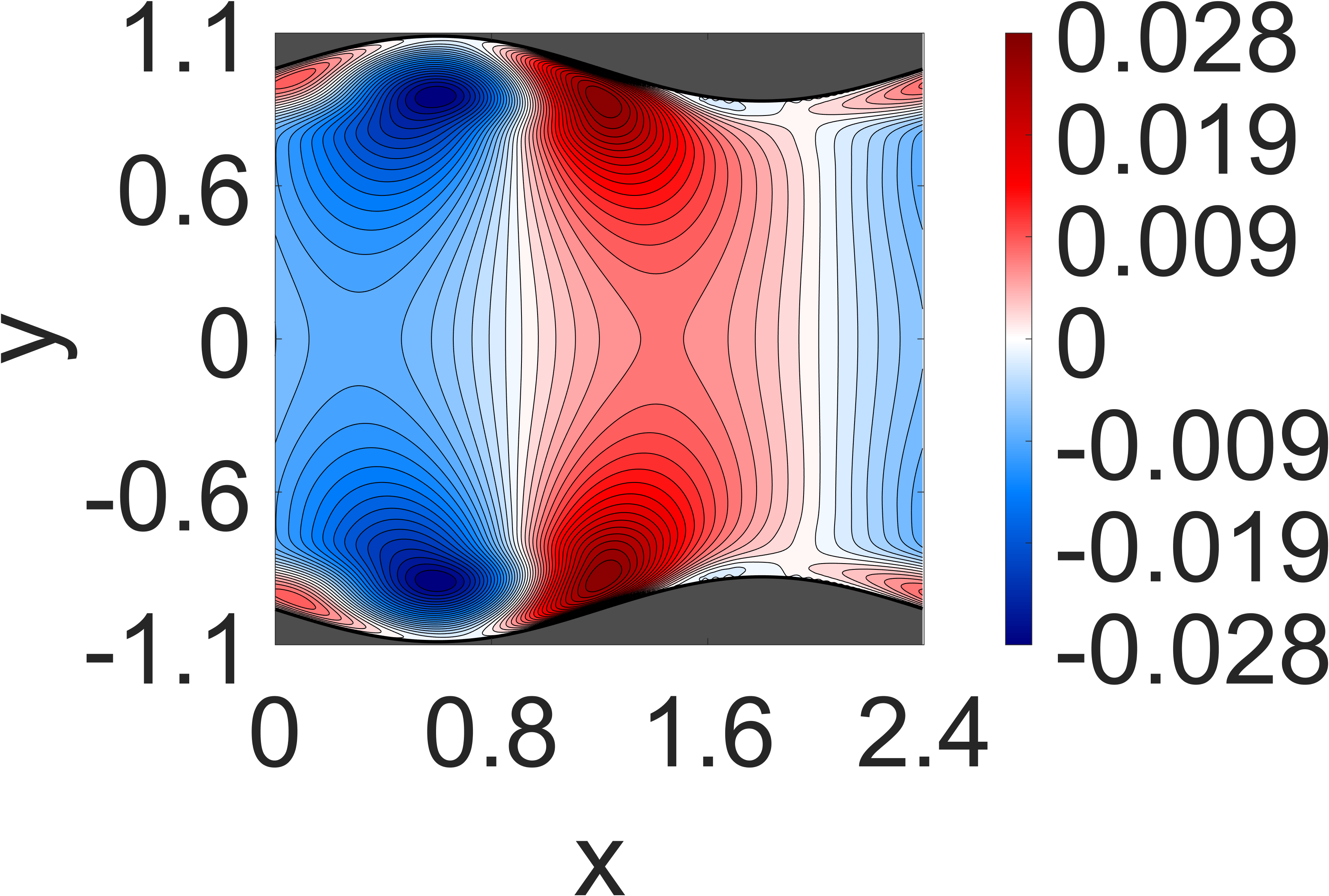}%
    }
    \caption{Matrix-free input-output analysis results at grid size $N_x \times N_y=400\times400$, showing (a) streamwise forcing mode ($\widehat{f}_x$), (b) streamwise response mode ($\widehat{u}$), (c) wall-normal forcing mode ($\widehat{f}_y$), and (d) wall-normal response mode ($\widehat{v}$).   All panels are associated with flow between streamwise wavy walls at $Re = 1500$, $k_z = 1$, and $\omega = 1$.
    }
    \label{fig:forcing_response_results_wavywall_Re1500}
\end{figure}

Figure~\ref{fig:forcing_response_results_wavywall_Re1500} then shows streamwise and wall-normal input-output modes of flow between wavy walls at $Re=1500$ with $N_x\times N_y=400\times 400$ grids enabled by our matrix-free method, which shows some differences from the mode structures at $Re=500$ in figures~\ref{fig:forcing_response_results_wavywall} and \ref{fig:yzforcing_response_results_wavywall}. The streamwise forcing mode (figure~\ref{fig:forcing_response_results_wavywall_Re1500}(a)) retains its strong localized distribution near the upper and lower walls, indicating that disturbances originating in the near-wall regions remain the most effective forcing mechanisms. However, at $Re = 1500$, the forcing mode becomes more tightly confined to the wall boundaries and displays sharper gradients (figure~\ref{fig:forcing_response_results_wavywall_Re1500}(a)) compared with $Re=500$ results in figure~\ref{fig:forcing_response_results_wavywall}(a), suggesting that the most sensitive disturbance becomes more localized as the Reynolds number increases. The corresponding streamwise response modes observed in figure~\ref{fig:forcing_response_results_wavywall_Re1500}(b) at $Re = 1500$ show similar behavior compared with the response mode at $Re = 500$ throughout the domain. Figures~\ref{fig:forcing_response_results_wavywall_Re1500}(c) and \ref{fig:forcing_response_results_wavywall_Re1500}(d) depict the wall-normal forcing and response modes at $Re = 1500$. The wall-normal forcing mode is observed to be more concentrated around the wavy wall, displaying sharper gradients than those observed at $Re = 500$ (figure~\ref{fig:yzforcing_response_results_wavywall}(a)). The wall-normal response mode at $Re = 1500$ (figure~\ref{fig:forcing_response_results_wavywall_Re1500}(d)) shows large-scale structures that are recirculation-dominant.

\begin{figure}[!htbp]
    \centering

    \subfloat[]{%
        \includegraphics[width=0.48\linewidth]{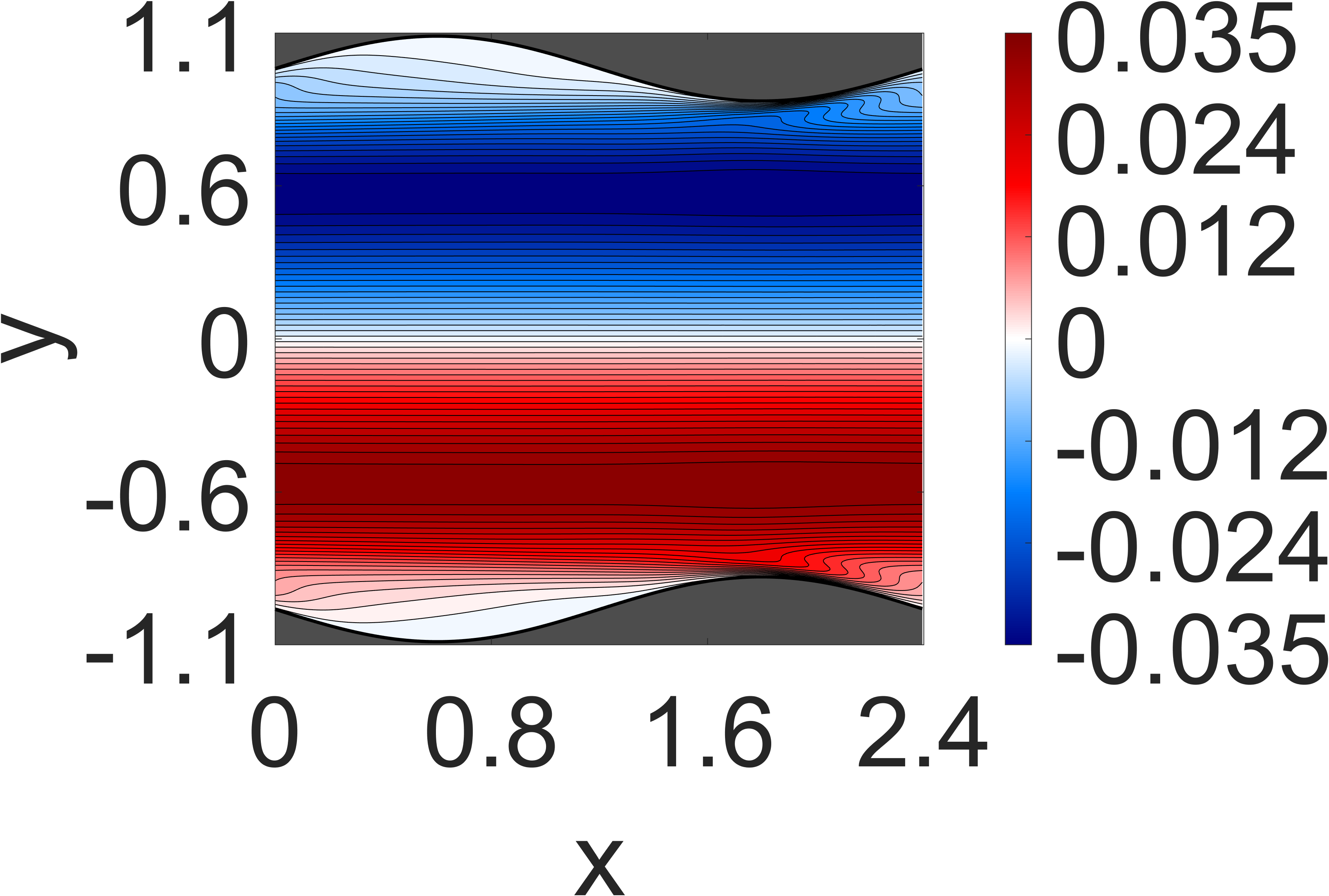}%
    }
    \hfill
    \subfloat[]{%
        \includegraphics[width=0.48\linewidth]{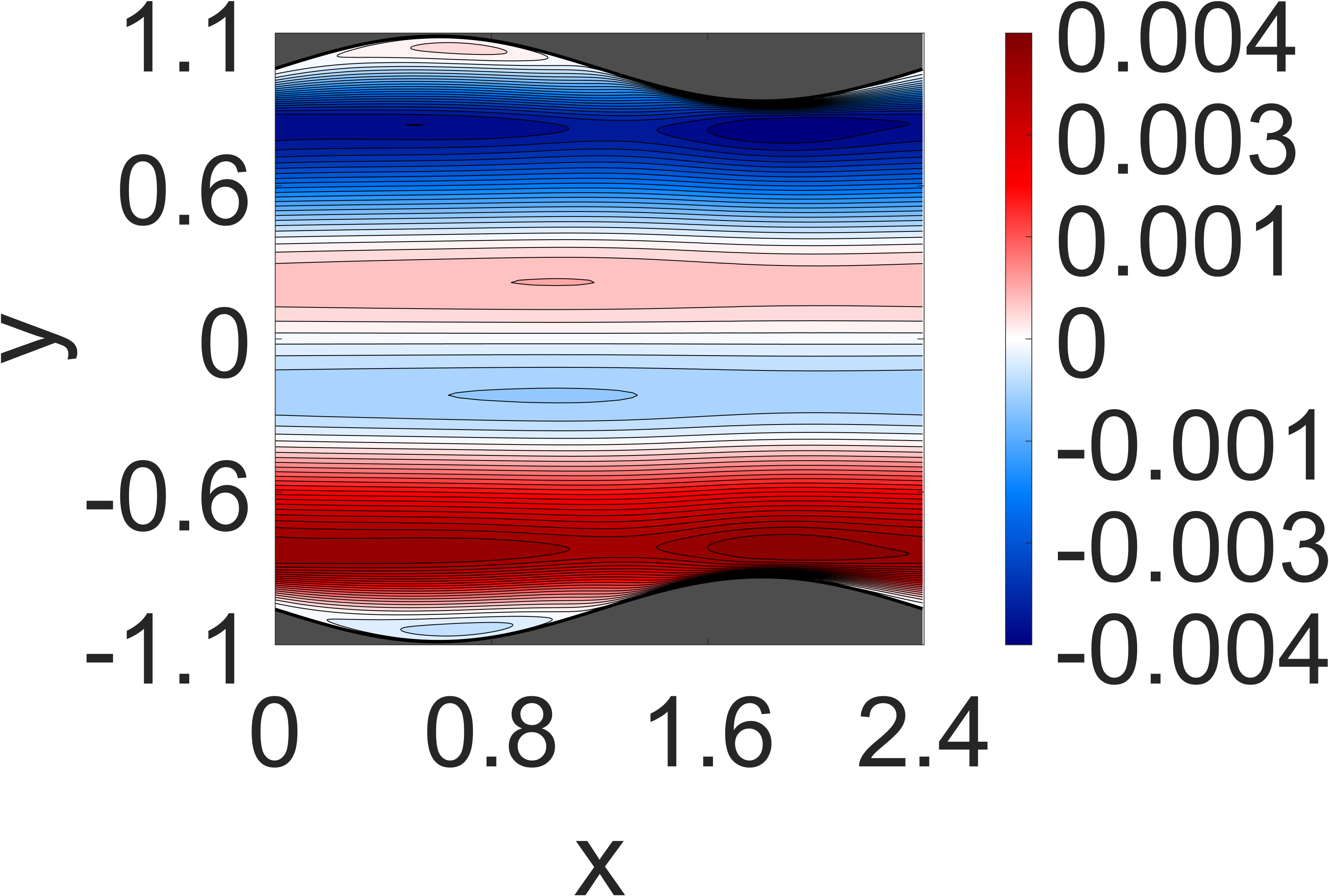}%
    }
    \vspace{-2ex}
    \subfloat[]{%
        \includegraphics[width=0.48\linewidth]{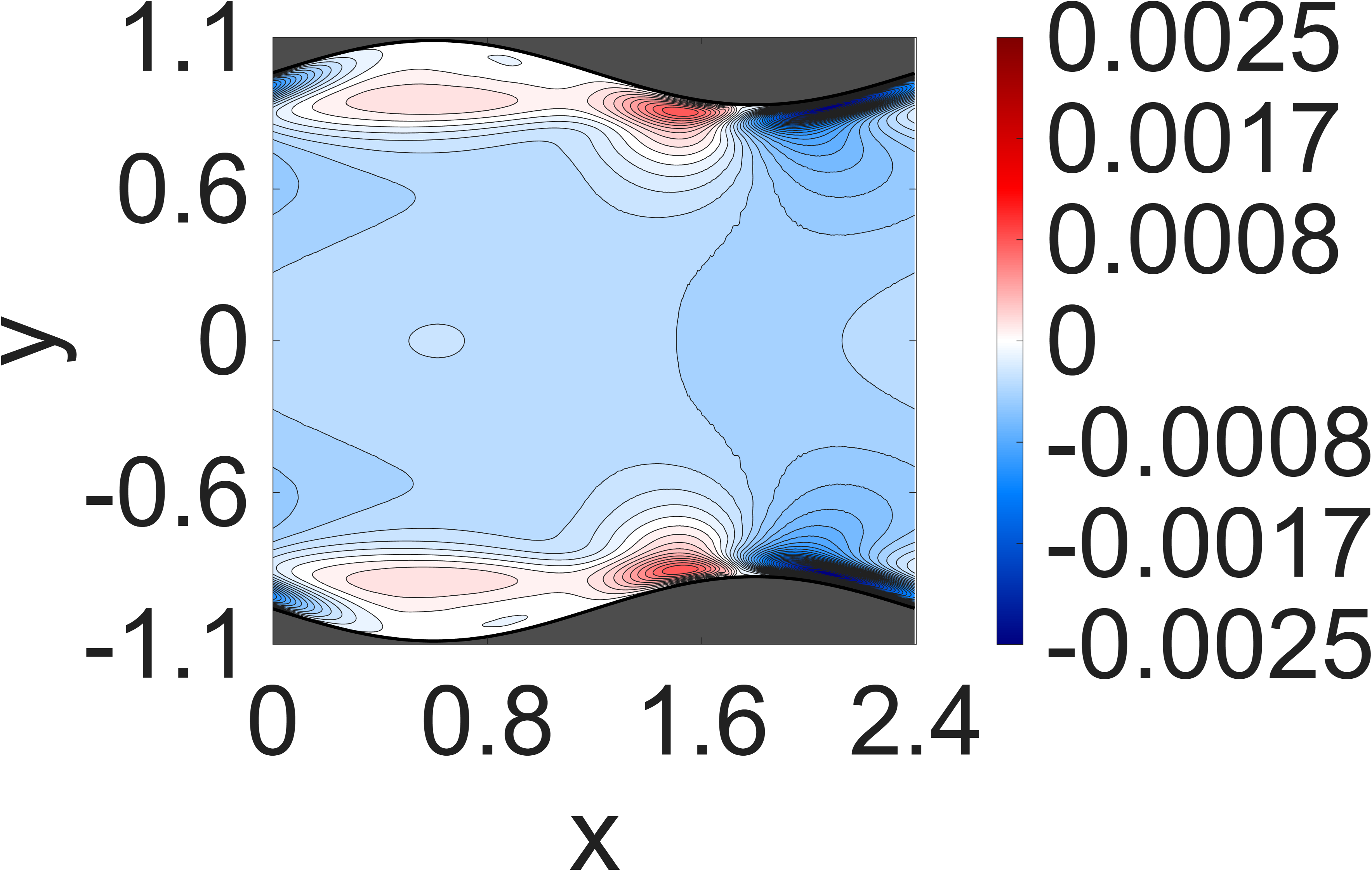}%
    }
    \hfill
    \subfloat[]{%
        \includegraphics[width=0.48\linewidth]{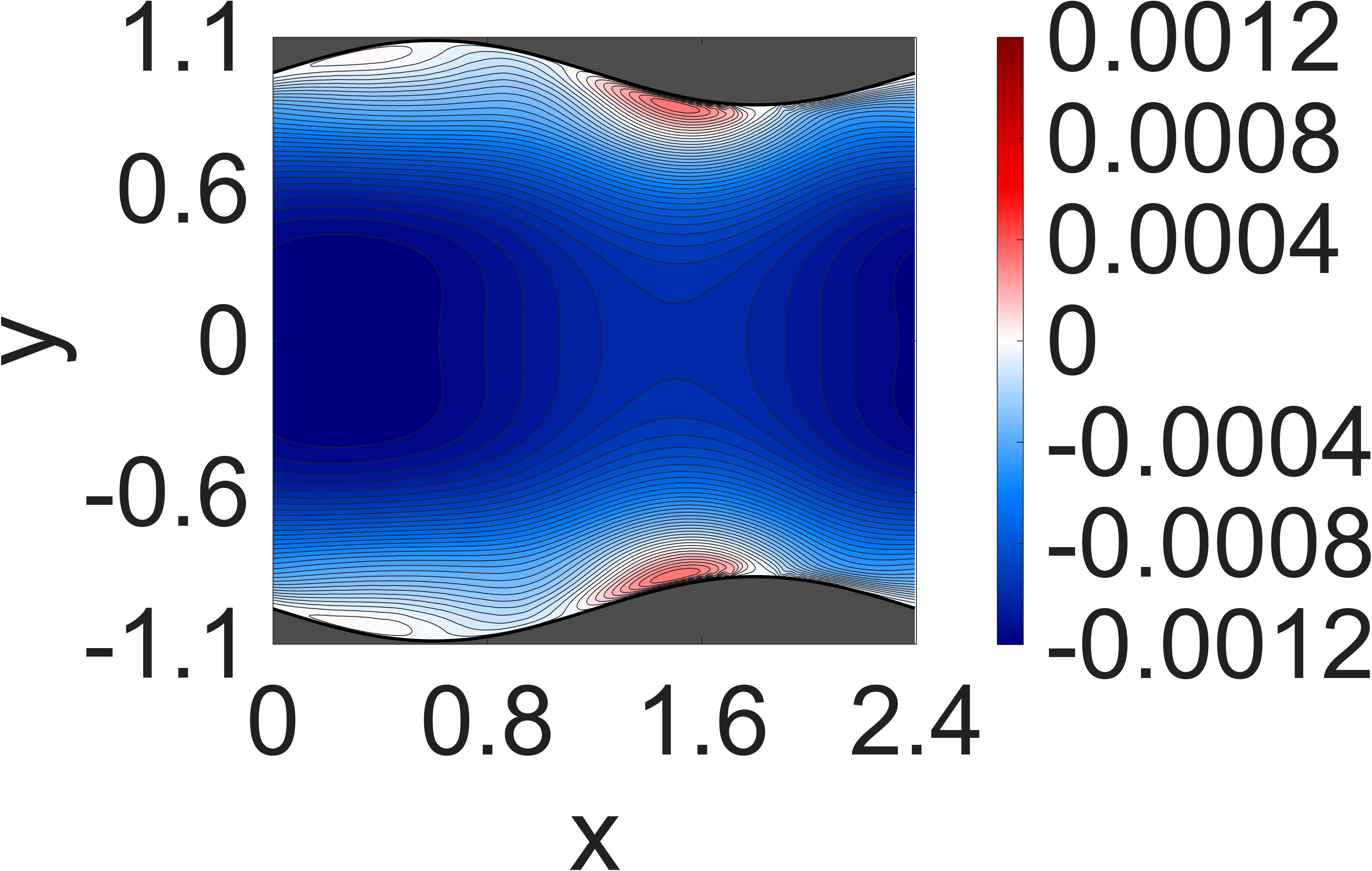}%
    }
    \caption{Matrix-free input-output analysis results at grid size $N_x \times N_y=400\times400$, showing (a) streamwise forcing mode ($\widehat{f}_x$), (b) streamwise response mode ($\widehat{u}$), (c) wall-normal forcing mode ($\widehat{f}_y$), and (d) wall-normal response mode ($\widehat{v}$). All panels are associated with flow between streamwise wavy walls at $Re = 1500$, $k_z = 0.066$, and $\omega = 0.1$.
    }
    \label{fig:forcing_response_results_wavywall_Re1500_kz0.066_omega0.09}
\end{figure}

Figure~\ref{fig:forcing_response_results_wavywall_Re1500_kz0.066_omega0.09} presents the forcing and response modes at $Re = 1500$ at a low temporal frequency $\omega = 0.1$ and a small spanwise wavenumber $k_z=0.066$. The low-frequency mode is known to be challenging for a time-stepping-based approach as it requires a longer time for integration \citep{farghadan2025scalable}. Our matrix-free input-output results in figure~\ref{fig:forcing_response_results_wavywall_Re1500_kz0.066_omega0.09} ($\omega=0.1$) require CPU time of $5.68\times 10^5$~s, about $2.3$ times that required for the high-frequency mode at $\omega=1$ in figure~\ref{fig:forcing_response_results_wavywall_Re1500}, which requires CPU time of $2.43\times 10^5$~s. Regarding GMRES iteration numbers, results in figure~\ref{fig:forcing_response_results_wavywall_Re1500_kz0.066_omega0.09} ($\omega=0.1$ and $k_z=0.066$) require an average of $1844$ inner iterations and $7.84$ outer iterations for GMRES, while for results in figure~\ref{fig:forcing_response_results_wavywall_Re1500} with a higher frequency and wavenumber ($\omega=k_z=1$), GMRES requires an average of $1165$ inner iterations and $5.03$ outer iterations to converge. The forcing and response modes at a low temporal frequency and spanwise wavenumber (figure~\ref{fig:forcing_response_results_wavywall_Re1500_kz0.066_omega0.09}) are also significantly different from those at a high frequency and spanwise wavenumber (figure~\ref{fig:forcing_response_results_wavywall_Re1500}). The streamwise forcing and response modes depicted in figures~\ref{fig:forcing_response_results_wavywall_Re1500_kz0.066_omega0.09}(a) and \ref{fig:forcing_response_results_wavywall_Re1500_kz0.066_omega0.09}(b) suggest that the most sensitive streamwise forcing disturbance with $\omega=0.1$ is not a localized near-wall disturbance but rather a large-scale forcing spanning the entire domain. The wall-normal forcing mode in figure~\ref{fig:forcing_response_results_wavywall_Re1500_kz0.066_omega0.09}(c) shows strong concentration near the wave crest, close to where the flow separates. The corresponding wall-normal response mode exhibits an amplified response in approximately the same locations near the wave crest and a stronger amplified region near the channel center (figure~\ref{fig:forcing_response_results_wavywall_Re1500_kz0.066_omega0.09}(d)), uncovering an efficient forcing-response pathway.

\FloatBarrier
\section{Conclusion}
\label{sec:conclusion}

This work proposes a matrix-free method with a physics-informed preconditioner to efficiently perform input-output analysis of wall-bounded shear flow associated with two-dimensional base flows. Our matrix-free input-output analysis only needs to describe the action of the spatiotemporal frequency response operator and its adjoint operator, without explicitly forming the large-scale discretized matrix. To evaluate the actions of the frequency response operator and its adjoint, we use GMRES to iteratively solve the associated large-scale systems of linear equations. To accelerate the convergence of GMRES, we designed a novel physics-informed preconditioner based on the resolvent operator associated with the streamwise-averaged base flow, which is applied to each streamwise Fourier mode. The preconditioner employed here will be exact for flow that is homogeneous in the streamwise direction, such as plane Poiseuille flow (i.e., channel flow between two parallel flat plates).

We demonstrate the accuracy and computational efficiency of the proposed matrix-free approach by performing an input-output analysis for channel flow between streamwise wavy walls. The sparse-matrix formulation with LU factorization \cite{george2026biglobal} is employed as a benchmark to quantify the reduction in memory usage and computational cost achieved by the matrix-free approach. For flow between streamwise wavy walls with grid $N_x=N_y=170$, the matrix-free method is $19 $ times faster than the sparse-matrix method, while consuming only $1.8 \%$ of the memory demanded by the sparse-matrix method. Additionally, we compare the matrix-free implementation using our physics-informed resolvent-based preconditioner with a Laplacian-based preconditioner. The Laplacian-based preconditioner requires more than $10^3$ times as many GMRES inner iterations as the resolvent-based preconditioner on the $140\times140$ grid. This comparison highlights the importance of preconditioners for convergence rate and scalability in matrix-free methods for input-output analysis of wall-bounded shear flows. It further demonstrates the advantages of our physics-informed resolvent-based preconditioner over a Laplacian-based preconditioner for the GMRES solver within input-output analysis.

Our matrix-free method allows us to perform input-output analysis of wavy-wall channel flow with a grid up to $N_x\times N_y=600\times 600$, which corresponds to $\mathcal{O}(10^6)$ degrees of freedom for the state-space variable $\boldsymbol{\Psi}$. We also leverage this matrix-free method to perform input-output analysis of flow between streamwise wavy walls at a higher Reynolds number $Re=1500$, showing a thinner peak of the forcing mode compared with the results at a lower Reynolds number.

The proposed matrix-free method avoids the explicit construction and inversion or LU factorization of the large-scale discretized operator for flows associated with two-dimensional base flows, providing a viable alternative in input-output analysis to the traditional full-matrix method, sparse-matrix method \cite{george2026biglobal,rolandi2024invitation}, time-stepping-based method \cite{monokrousos2010global,martini2021efficient,farghadan2025scalable}, or frequency-domain method with a Laplacian-based preconditioner \cite{brynjell2017computing}. In the future, we aim to extend this matrix-free input-output analysis method to flows associated with complex three-dimensional base flows, where the state-space dimension can easily exceed $\mathcal{O}(10^6)$. Another ongoing effort is to leverage this matrix-free framework to conduct a more comprehensive input-output analysis at high Reynolds numbers to uncover the underlying flow physics and inform flow control.

\section*{Acknowledgements}

This research was supported by the National Science Foundation through grant number CBET 2542711 (J.G. and C.L.). B.W. acknowledges support from the National Science Foundation through grant number DMS 2532634. The computational work for this project was conducted using resources provided by the Storrs High-Performance Computing (HPC) cluster. We extend our gratitude to the UConn Storrs HPC and its team for their resources and support, which aided in achieving these results. The computational resources for this project were also provided by the NSF ACCESS program (project number: PHY240243), allowing us to use the Bridges-2 cluster in the Pittsburgh Supercomputing Center.

\section*{Data availability}

The data and code of this paper are publicly available at \href{https://doi.org/10.5281/zenodo.22691669}{https://doi.org/10.5281/zenodo.22691669}.

\section*{Author Contributions Statement}

J.G.: Data curation; Formal analysis; Methodology; Visualization; Writing – original draft. B.W.: Formal analysis; Methodology; Writing – review \& editing.  C.L.: Data curation; Formal analysis; Methodology; Funding acquisition; Project administration; Resources; Supervision; Visualization; Writing – review \& editing.

\vspace{-1ex}
\bibliography{references_clean}

\vspace{12pt}

\end{document}